\documentclass[11pt]{article}

\PassOptionsToPackage{numbers, compress}{natbib}
\usepackage{amsmath,amssymb,amsthm,fullpage,mathrsfs,pgf,tikz,caption,subcaption,mathtools}
\usepackage{thmtools}
\usepackage[ruled,vlined,linesnumbered]{algorithm2e}
\usepackage{natbib}
\usepackage[utf8]{inputenc} 
\usepackage[T1]{fontenc}    
\usepackage{hyperref}       
\usepackage{url}            
\usepackage{booktabs}       
\usepackage{amsfonts}       
\usepackage{nicefrac}       
\usepackage{microtype}      
\usepackage{times}
\usepackage[margin=1in]{geometry}
\usepackage{bbm}
\usepackage{enumitem}
\usepackage{xcolor}
\usepackage{cleveref}
\usepackage{bm}

\usepackage{authblk}

\newcommand{\btdist}{\operatorname{Beta}} 
\newcommand{\ber}{\operatorname{Ber}} 

\newcommand{\set}[1]{\left\{#1\right\}}
\newcommand{\inprod}[1]{\left \langle #1 \right \rangle}

\DeclareMathOperator{\col}{col}

\newtheorem{theorem}{Theorem}[section]

\newtheorem{proposition}[theorem]{Proposition}
\newtheorem{lemma}[theorem]{Lemma}
\newtheorem{definition}[theorem]{Definition}

\newtheorem{remark}[theorem]{Remark}

\newtheorem{claim}[theorem]{Claim}

\newcommand{\R}{\mathbb{R}}

\DeclareMathOperator{\poly}{poly}

\DeclareMathOperator*{\argmin}{arg\,min}

\newcommand{\var}{\text{Var}}

\newcommand{\E}{\mathbb{E}}

\author[1]{Nirjhar Das\footnote{Part of work done when author was at Indian Institute of Science. Supported in part by the Walmart Center for Tech Excellence at IISc (CSR Grant WMGT-23-0001).}}
\author[2]{Max Hopkins\footnote{Supported by NSF Award DMS-2424441.}}
\author[3]{Arka Ray\footnote{Supported in part by the Walmart Center for Tech Excellence at IISc (CSR Grant WMGT-23-0001).}}
\author[1]{Nathan Tung}
\affil[1]{Stanford University, \{\href{mailto:dnirjhar@stanford.edu}{dnirjhar}, \href{mailto:ntung@stanford.edu}{ntung}\}@stanford.edu}
\affil[2]{Institute for Advanced Study, Princeton, \href{mailto:nmhopkin@ias.edu}{nmhopkin@ias.edu}}
\affil[3]{Indian Institute of Science, \href{mailto:arkaray@iisc.ac.in}{arkaray@iisc.ac.in}}
\title{Concentration on HDX: Simplified and Optimized}
\date{}
\begin{document}
\maketitle
\begin{abstract}
    High-dimensional expanders have played a major role in recent breakthroughs in PCP, agreement tests, and pseudorandomness.
    A key part of this success can be attributed to their exceptional concentration and sampling properties that arise from a powerful `local-to-global' framework: local spectral guarantees (called \emph{local spectral expansion}) lead to strong \textit{global} pseudo-independence properties, closely resembling product distributions despite their sparsity and inherent correlations.
    
    In this paper, we ask how closely local spectral expanders match truly independent distributions through the lens of two classical probabilistic questions:
    \begin{enumerate}
        \item \emph{Concentration of measure}: How often does the sample mean significantly deviate from the true mean? The celebrated Chernoff-Hoeffding bound, which states this deviation is subgaussian for independent random variables, resolves this question for product distributions.

        \item 
        \emph{Hitting-set bounds}: Given a subset of the vertices $A \subseteq V$, what is the probability we draw a hyperedge entirely contained within $A$? For $d$ independently drawn vertices, the probability of containment is simply $\mu^d$, where $\mu$ is the measure of $A$.
    \end{enumerate}

    We resolve the first question for local spectral expanders by proving an optimal subgaussian Chernoff bound of $\exp(-\Omega(\eta \alpha^2 d))$ for any $d$-dimensional simplicial complex whose links of $(d-2)$-dimensional faces have spectral expansion $\frac{1-\eta}{d-1}$ for $\eta \in (0, 1]$---hence our bound holds all the way up to the fundamental \textit{trickle-down threshold} of $\frac{1}{d-1}$.
    For the second question, we establish a multiplicative hitting-set bound for one-sided $\lambda$-local spectral expanders, showing that a vertex set of measure $\mu$ contains a random $d$-set with probability at most $\mu(\mu + (d-1)\lambda)^{d-1}$ and eliminating the additive $\lambda$ error present in prior work.

     Finally, we `bootstrap' these bounds to obtain analogous statements for \textit{higher-order} substructures, e.g., we may ask for a family of \textit{$i$-sets}, whether a random $d$-set is contained in or sees them in an appropriate fraction.
     We hope these would lead to further improvements in agreement testing, codes, etc.
\end{abstract}

\newpage

\section{Introduction}
High-dimensional expanders (HDX) are sparse, highly structured hypergraphs that generalize expander graphs to higher dimensions.
Over the past decade, HDX have emerged as a central tool across theoretical computer science and mathematics, driving breakthroughs in Markov chain mixing and approximate sampling \cite{anari2019log,anari2020spectral}, classical and quantum coding theory \cite{dinur2022locally,panteleev2022asymptotically, gur20253}, pseudorandomness \cite{hsieh2025explicit}, and probabilistically checkable proofs \cite{dinur2017high,gotlib2022list,bafna2024characterizing,dikstein2024agreement,dikstein2024low,bafna2024constant,bafna2024quasi}.

One natural way to view expansion is as a relaxation of the notion of independence.
Indeed a bipartite graph\footnote{We consider bipartite graphs for the ease of presentation and the bipartiteness assumption can be dropped.} $G=(V=L \sqcup R,E)$ is a $\lambda$-spectral expander if and only if for every $f: L \to \mathbb{R}$ and $g: R \to \mathbb{R}$
\[
    \underset{\{u,v\}\sim E}{\E}[f(u)g(v)]=\underset{\{u,v\}\sim L\times R}{\E}[f(u)g(v)]\pm \lambda\sqrt{\var(f)\var(g)},
\]
so we may think of $G$ as a distribution on $L\times R$ that `spectrally approximates' the uniform product distribution on $L \times R$ (equivalently, a complete bipartite graph).

In this work, we consider \emph{local spectral expansion} on hypergraphs.
Roughly speaking, a hypergraph $X \subseteq {V \choose d}$, which we may think of as a distribution over $d$-sized subsets of vertices, is a $\lambda$-local-spectral expander if its variables are `spectrally pairwise independent' in the above sense, and, moreover, this holds even after \textit{conditioning} on a subset of up to $d-2$ vertices appearing in the hyperedge. Thus in this sense local-spectral expansion may be thought of as a local pairwise spectral approximation to independence.


Recent years have seen the development of a powerful `local-to-global' framework 
showing such local spectral guarantees often lead to strong \textit{global} pseudo-independence properties of the hypergraph $X$. One of the most basic such properties is \textit{concentration of measure}. When $X={V \choose d}$ is the complete $d$-uniform hypergraph, the celebrated Chernoff-Hoeffding bound~\cite{chernoff1952measure,hoeffding1963probability} (without replacement) states that for any function $f: V \to [0,1]$ on the vertices, the sum of $f$ across a random hyperedge concentrates tightly around its mean:
\[
\underset{s \sim \binom{V}{d}}{\Pr}\left[\left\vert \frac{1}{d} \sum_{v \in s} f(v) - \mathbb E[f] \right\rvert > \alpha\right] \leq 2 \exp\left(- \frac{1}{3} \alpha^2 d\right).
\]

Given the view of local-spectral HDX as pseudo-independent distributions, it is natural to ask whether this bound extends to $\lambda$-local-spectral expanders. Does the sample average $\frac{1}{d}\sum_{i=1}^d f(v_i)$ over a uniformly random hyperedge $\{v_1, \dots, v_d\} \in X(d)$ concentrate around the global mean $\mathbb{E}_{v \sim V}[f(v)]$? That is, for a given $\alpha > 0$, we ask:
\begin{center}
\emph{What is the smallest upper bound $\beta(\alpha, d, \lambda)$ such that}
\end{center}
\begin{equation}
\label{eq:concentration}
    \Pr_{s \sim X(d)}\left[\left |\frac{1}{d}\sum\limits_{v \in s}f(v) - \mathbb{E}[f]\right| > \alpha\right] \leq \beta(\alpha, d, \lambda)?
\end{equation}

A second fundamental question is that of \textit{containment}, also called a \textit{hitting-set bound}. Given a subset of the vertices $A \subseteq V$, what is the probability we draw a hyperedge entirely contained within $A$? If the variables were drawn independently, the probability would simply be $\mu^d$, for $\mu$ the measure of $A$. Thus we similarly ask for any set $A \subseteq V$ with measure $\mu>0$:
\begin{center}
\emph{What is the smallest upper bound $\gamma(\mu, d, \lambda)$ such that}
\end{center}
\begin{equation}
\label{eq:hitting-set-intro}
    \Pr_{\sigma \sim X(d)}\left[\sigma \subseteq A \right] \leq \gamma(\mu, d, \lambda)?
\end{equation}

We note that \Cref{eq:concentration,eq:hitting-set-intro} are both well understood for other classic pseudorandom distributions, such as \textit{walks} on expanders \cite{ajtai1987deterministic,Gillman98}. Understanding these quantities on HDX is important not only in their own right, but also because, due to HDX's recursive structure, these bounds can be `bootstrapped' to obtain analogous statements for \textit{higher-order} substructures, e.g., we may ask for a family of \textit{$i$-sets}, whether a random $d$-set is contained in or sees them in an appropriate fraction. Such higher order variants play a pivotal role in agreement testing and PCPs~\cite{dinur2017high,bafna2024characterizing,dikstein2024agreement,bafna2024quasi}, and no other sparse distributions are known to satisfy them.

\subsection{Our Contributions}
To formally state our results, we move to the language of simplicial complexes:
for a $d$-uniform hypergraph $X(d)$, we consider the $d$-dimensional simplicial complex $X=\set{\emptyset}\sqcup X(1)\sqcup X(2)\sqcup \cdots \sqcup X(d)$, where the set of $i$-dimensional sets $X(i)$ contains subsets (referred to as faces from hereon) with cardinality $i$ of hyperedges in $X(d)$.
We will work with \textit{weighted} complexes which also specify a probability density $\pi_d$ on the top level $X(d)$, which induces a marginal probability density $\pi_k$ on each $X(k)$ by first sampling $t\sim \pi_d$, then a uniformly random subface $s\subseteq t$ of size $k$.

$X$ is a $\lambda$-local-spectral expander if (a) the underlying graph of $X$ (i.e.\ the weighted graph with vertices $X(1)$, edges $X(2)$, and weights $\pi_2$, sometimes called its \textit{$1$-skeleton} or \textit{base graph}) is a $\lambda$-spectral expander,
and (b) for any face $s\in X$ with dimension at most $d-2$, the underlying graph of the $s$-link $X_s=\set{\tau\setminus s\ |\ \tau \in X,\ \tau\supseteq s }$ is also a $\lambda$-spectral expander.
Furthermore, $X$ is a $\lambda$-top-link expander if for any face $s \in X$ of dimension exactly $d-2$, the link $X_s$ is a $\lambda$-spectral expander. Note that top-link expanders are more general objects than local-spectral expanders. See \Cref{sec:prelims} for more detailed discussion.

\paragraph{Chernoff bounds on HDX.}

Building on the seminal work of \cite{dinur2017high}, \cite{dikstein2024chernoff} showed that any complex $X$ whose co-dimension two links have expansion $\lambda < \frac{1}{d-1}$ satisfies concentration $\beta(\alpha, d, \lambda) \leq \exp(-\alpha \sqrt{d})$ (called `sub-exponential' concentration),\footnote{Formally, here and throughout we must also assume all links have connected base graphs.} and, conversely, that at expansion \textit{exactly} $\frac{1}{d-1}$, no non-trivial concentration holds.\footnote{The authors call this bound, $\lambda=\frac{1}{d-1}$, the `trickle-down threshold'. It is the expansion beyond which `local-to-global' analysis becomes possible, and, in particular, the point at which expansion of co-dimension two links implies expansion of the base graph, the so-called `trickle down theorem' \cite{oppenheim2018local}.} The authors further showed that assuming very strong (two-sided) expansion $\lambda \leq \exp(-d)$, this could be improved to $\exp(-\alpha^2 d)$ (sub-gaussian concentration), matching Chernoff-Hoeffding. They left open determining the true behavior of the tail near the threshold $\frac{1}{d-1}$: are HDX sub-exponential, or sub-gaussian?

We resolve this problem completely: any complex $X$ whose top links have expansion $\lambda \in [0,\frac{1}{d-1})$ satisfies sub-gaussian concentration matching the traditional Chernoff-Hoeffding bound.

\begin{restatable}{theorem}{hdxChernoff}
\label{thm:chernoff-one-sided-d-vs-1}
    Let $X$ be a $\frac{1-\eta}{d-1}$-top-link expander for some $\eta \in (0,1]$. Then for every $f: X(1) \to [0,1]$ and every $\alpha > 0$, we have
    \[
    \Pr_{s \sim \pi_d}\left[\left |\frac{1}{d}\sum\limits_{v \in s}f(v) - \mathbb{E}[f]\right| > \alpha\right] \leq 2\exp\left(-\frac{\eta}{4}\alpha^2 d\right).
    \]
\end{restatable}
An immediate corollary of this bound is a Chernoff bound for \textit{spectrally independent} complexes \cite{anari2020spectral}, a variant of local-spectral expansion used heavily in the MCMC literature. A complex is called $B$-spectrally independent if for every $i \geq 2$, the underlying graph of every link of faces of dimension $d-i$ has $\lambda_2 \leq B/i$. An application of \Cref{thm:chernoff-one-sided-d-vs-1} then shows that such distributions exhibit a $\exp(-\Omega(\frac{1}{B}\alpha^2 d))$ tail.\footnote{To prove this, one applies \Cref{thm:chernoff-one-sided-d-vs-1} to the $d/B$-skeleton of $X$, and `lifts' the resulting concentration bound back to the top level. The formal argument is given in \cite[Lemma 4.15, Corollary 7.4]{dikstein2024chernoff}.}

Note that as $\eta \to 0$, i.e., as the top-link expansion approaches $\frac{1}{d-1}$, \Cref{thm:chernoff-one-sided-d-vs-1} becomes trivial. Indeed, \cite{dikstein2024chernoff} showed such behavior is necessary, but it is natural to ask if the \textit{rate} at which the tail decays, i.e., the $\eta$-dependence, is tight. We show this is indeed the case: for every $\eta \in (0,1)$, we construct a $\frac{1-\eta}{d-1}$-top-link expander matching the tail bound of \Cref{thm:chernoff-one-sided-d-vs-1} from below.
\begin{restatable}{proposition}{chernoffTight}
\label{prop:chernoff-tight}
For every $d \geq 2$ and $0 < \eta < 1$, there is a $d$-dimensional simplicial complex $X$ with
$\frac{1-\eta}{d-1}$-top-link expansion,
together with a function $f:X(1)\to [0,1]$ with $\E [f] = 1/2$ and
\[
    \underset{\{v_1, \dots, v_d\}\sim \pi_d}{\Pr}\left [\frac{1}{d}\sum_i f(v_i) - \frac{1}{2} \geq \frac{1}{8}\right] \geq \frac{1}{24}e^{-2\eta d}.
\]
\end{restatable}

\paragraph{Hitting-Set Bounds.}

Hitting-set bounds, often in the form of high dimensional `mixing'-type lemmas, have long been studied in the HDX literature, but typically come with poor additive error in $\lambda$, \cite{parzanchevski2016isoperimetric,parzanchevski2017mixing,oppenheim2020local,dikstein2019agreement,alev2020list,jeronimo2021near,dikstein2024chernoff}, e.g., \cite{dikstein2024chernoff} prove a bound roughly of the form $\gamma(\mu,d,\lambda) \leq \mu^{d}+\poly(d)\lambda\mu$. On the other hand, classical hitting-set bounds for walks on expanders scale like $\mu(\mu+\lambda)^{d-1}$, and this dependence is critical in application: could an analogous bound hold on HDX? We prove this is indeed the case, up to replacing $\lambda$ with the dimension-dependent term $(d-1)\lambda$.

\begin{restatable}[Hitting-set bound]{theorem}{hittingset}
\label{thm:hitting}
Let $X$ be a $d$-dimensional, one-sided $\lambda$-local-spectral expander with $\lambda \geq 0$. For every $A\subseteq V$, writing
$\mu=\pi_1(A)=\sum_{v\in A}\pi_1(v)$, we have
\begin{equation}\label{eq:hitting}
  \displaystyle
  \Pr_{\sigma\sim\pi_d}[\sigma\subseteq A]
  \le\mu(\mu+(d-1)\lambda)^{d-1}.
\end{equation}
More generally, for every $f:V\to[0,1]$ and $\mu=\E_{\pi_1} f$,
\begin{equation}\label{eq:functional}
  \displaystyle
  \underset{\sigma\sim\pi_d}{\E}\left[\prod_{v\in\sigma}f(v)\right]
  \le \mu(\mu+(d-1)\lambda)^{d-1}.
\end{equation}
\end{restatable}


Unlike our Chernoff bound, we conjecture that \Cref{eq:hitting} is not tight, and in fact the bound $\prod_{i=0}^{d-1}(\mu+i\lambda)$ may hold. From the lower bound side, we prove only a weaker necessary condition following \cite{dikstein2024chernoff} showing that top-link expansion strictly better than $\frac{1}{d-1}$ is required for hitting set. It would be interesting to prove a tighter lower bound, e.g., matching the conjectured bound.

\paragraph{Higher Order Bounds}

We can interpret the Chernoff bound as asking whether, for any set of vertices $A\subseteq X(1)$, a random $d$-face ``sees'' the right proportion of vertices in $A$. A natural generalization of this question is to ask the same question for any set of \textit{$i$-faces} $A\subseteq X(i)$, namely:
\begin{center}
\emph{does a random $d$-face $\sigma$ contain close to $\pi_i(A)=\sum_{t\in A}\pi_i(t)$ proportion of the $i$-faces in $A$?}
\end{center}
Such results, sometimes called `inclusion sampling', are a key component in agreement testing~\cite{dinur2017high, dikstein2019agreement, kaufman2020local, dikstein2024agreement, bafna2024characterizing}.
\cite{dikstein2024chernoff} used a bootstrapping argument to show such a result from their Chernoff bound.
We use a streamlined version of their argument along with \Cref{thm:chernoff-one-sided-d-vs-1} to show the following bound.
\begin{restatable}{corollary}{dviSampling}
\label{cor:chernoff-one-sided-d-vs-i}
    Let $X$ be a $\frac{1-\eta}{d-1}$-top-link expander for some
    $\eta\in(0,1]$. Then, for every $1\leq i\leq d$ and every
    $f:X(i)\to[0,1]$, given any $\alpha > 0$, it holds that
    \begin{align*}
        \Pr_{s\sim X(d)}\bigg[\left|\mathbb E_{\tau\subseteq s}[f(\tau)] - \mathbb E[f]\right| > \alpha\bigg] \leq 5\exp\left(-\frac{7}{96} \eta \alpha^2 \frac{d}{i}\right).
    \end{align*}
\end{restatable}

We also prove an analogous higher order statement for hitting-set, albeit under a slightly stronger two-sided assumption (i.e., the graph underlying each link is a two-sided rather than one-sided expander).
\begin{restatable}[Hitting-set bound for $i$-sets]{corollary}{dviHitting}
\label{cor:hitting-d-vs-i}
Let $X$ be a $d$-dimensional, two-sided $\lambda$-local-spectral
expander. For every $i \leq d$, $A\subseteq X(i)$ of density $\mu=\pi_i(A)$, we have
\begin{align*}
    \Pr_{\sigma\sim\pi_d}\left[\binom{\sigma}{i}\subseteq A\right]
    \leq
    \mu\left(\mu+(d-1)\lambda\right)^{\lfloor \frac{d}{i} \rfloor-1}.
\end{align*}
\end{restatable}

\subsection{Proof Overview}
\label{sec:overview}
\paragraph{HDX-Chernoff: Hoeffding's Method.}
Our proof of \Cref{thm:chernoff-one-sided-d-vs-1} is a direct generalization of Hoeffding's classic exponential-tilting argument \cite{hoeffding1963probability}, rephrased in the language of simplicial complexes and link expansion. Below we review Hoeffding's original proof and how it may be adapted to our setting.

Suppose we sample a top face $\sigma = \{v_1, \dots, v_d\} \sim \pi_d$ and wish to bound the upper tail of the sum $F(\sigma) = \sum_{v \in \sigma} f(v)$ around its mean $\E_{\pi_d}[F] = d\,\E_{\pi_1}[f]$ for some $f: X(1) \to [0,1]$.
By Markov's inequality applied to the moment generating function, for any $t > 0$ and $\alpha > 0$,
\[
    \Pr_{\sigma \sim \pi_d}\!\big[F(\sigma) - \E_{\pi_d}[F] \geq \alpha d\big] 
    \leq \exp\!\big(-t\alpha d + \psi(t)\big),
\]
where 
\[
\psi(t) \coloneqq \log \E_{\pi_d}\!\big[\exp\big(t(F - \E_{\pi_d}[F])\big)\big]
\]
is the cumulant generating function (log-MGF). Our goal is therefore to find $t$ maximizing the exponent $t\alpha d-\psi(t)$, and, in particular, to find $t=\Theta(\alpha)$ such that $t\alpha d - \psi(t) \geq \Omega(\alpha^2 d)$, proving the Chernoff bound.

Toward this end, since $\psi(0) = \psi'(0) = 0$, observe that by Taylor's theorem we may bound $\psi(t)$ by the behavior of its second derivative, namely:
\[
\psi(t) \leq \frac{1}{2} t^2 \sup_{s \in [0,t]} \psi''(s),
\]
so it suffices to analyze $\psi''$.
A standard calculation (see, e.g., \cite[Lemma 3.6]{van2014probability}) shows that $\psi''(t)$ is precisely the variance of $F$ under the \emph{exponentially tilted measure} $\pi_{d,t}$ on $X(d)$, defined by
\[
    \pi_{d,t}(\sigma) \propto \pi_d(\sigma) \prod_{v \in \sigma} e^{t f(v)}, \qquad \psi''(t) = \var_{\pi_{d,t}}(F).
\]
Roughly speaking, in the standard proof of the Hoeffding bound, one would now apply independence of the variables to bound the variance of the sum $F(\sigma)=\sum_{v \in \sigma} f(v)$ by the sum of the variances (over the appropriate marginal distribution $\pi_{1,t})$, i.e.,
\begin{equation}\label{eq:Hoeffding-ind}
\var_{\pi_{d,t}}(F) = d\,\var_{\pi_{1,t}}(f).
\end{equation}
Applying Popoviciu's inequality ($\var_{\pi_{1,t}}(f) \leq 1/4$ since $f \in [0,1]$) immediately gives $\psi''(t) \leq d/4$, recovering Hoeffding's inequality $\psi(t) \leq t^2d/8$ and the classical Chernoff bound by setting $t=\Theta(\alpha)$.

Of course, our variables are not independent, so \Cref{eq:Hoeffding-ind} in general is missing a \textit{covariance} term when expanding the left-hand sum. The first key observation we will use, a standard fact from the HDX-MCMC literature (see, e.g., \cite{kaufman2020local,anari2021entropic,chen2022localization,alev2025expanderizing}), is that this extra covariance term is controlled by the expansion of the $1$-skeleton of $X$, in this case under the appropriate tilted measure.

Let's be slightly more formal. Recall that the distribution $\pi_{d,t}$, when viewed as a new measure for the top faces of $X$, induces measures $\pi_{i,t}$ on the lower levels of the complex, and in particular $\pi_{2,t}$ on edges, $\pi_{1,t}$ on vertices, and a corresponding $1$-skeleton walk operator $\mathsf A_t$. Setting $h = f - \E_{\pi_{1,t}}[f]$ and expanding $\var_{\pi_{d,t}}(F) = \E_{\sigma \sim \pi_{d,t}}[(\sum_{v \in \sigma} h(v))^2]$ into diagonal and off-diagonal terms yields the exact identity
\begin{align*}
    \var_{\pi_{d,t}}(F) &= d\,\var_{\pi_{1,t}}(f) + d(d-1)\langle h, \mathsf A_t h \rangle_{\pi_{1,t}}\\ 
    &\leq d\big(1 + (d-1)\lambda_2(\mathsf A_t)\big)\var_{\pi_{1,t}}(f).
\end{align*}
Thus, so long as the tilted $1$-skeleton of $X$ has expansion $\lambda_2(\mathsf A_t) \leq O(\frac{1}{d-1})$, we will recover $\psi''(t) \leq \var_{\pi_{d,t}}(F) \leq O(d)$ and the Chernoff bound will follow.

We are left with one remaining problem. Typical local-spectral expansion bounds the standard expansion of $X$'s 1-skeleton and its links; how can we bound the expansion of the \textit{tilted} 1-skeleton $\mathsf A_t$? Naively, this operator $\mathsf A_t$ may be quite complicated---in particular, it is \textit{not} simply the tilted distribution $\pi_2(u,v)e^{tf(u)}e^{tf(v)}$ as it would be in the independent case, and instead requires summing over all $d$-faces containing $\{u,v\}$.

Nevertheless, it turns out there is a completely elementary way to bound the expansion of $\mathsf A_t$ via the \textit{Trickle-Down Theorem} \cite{oppenheim2018local}, a fundamental result in the study of local-spectral expansion which states that if $X$ is a $\lambda$-top-link expander for $\lambda < \frac{1}{d-1}$, then the $1$-skeleton of $X$ has expansion $\lambda_2(\mathsf A) \leq \frac{\lambda}{1-(d-2)\lambda}$. To apply this to our tilted distribution, we need two main observations:

\begin{enumerate}
    \item \emph{Tilting respects co-dimension $2$ links:} As the tilt factor $\prod_{v \in \sigma} e^{t f(v)}$ factors over the vertices of $\sigma$, the induced measure of $\pi_{d,t}$ on the link $X_\tau$ of any co-dimension $2$ face $\tau \in X(d-2)$ simply reweights each edge $\{u,v\} \in X_\tau(2)$ multiplicatively by $e^{t f(u)}e^{t f(v)}$, i.e., unlike the $1$-skeleton, the co-dimension two links inherit the appropriate tilted graph measure.
    \item \emph{Eigenvalue stability under tilting:} The effect of this tilt on the second eigenvalue of the link cannot be too large. In particular, in \Cref{lem:random-walk-tilted-measure} we show reweighting any graph by $g(u)g(v)$ increases its second largest random-walk eigenvalue by a factor of at most $\frac{\max_u g(u)}{\min_v g(v)}$. In our case, with $g(\cdot) = e^{tf(\cdot)}$ this becomes at most $e^{|t|}$. Thus, for $|t| \leq \eta/2$, every co-dimension $2$ link under the tilted measure has second eigenvalue at most $\lambda_t = e^{|t|}\frac{1-\eta}{d-1} \leq \frac{e^{-\eta/2}}{d-1} < \frac{1}{d-1}$.
\end{enumerate}
Crucially, because $\lambda_t$ stays strictly below $\frac{1}{d-1}$, we can apply the trickle-down theorem  \emph{directly to the tilted complex $(X, \pi_{d,t})$} to bound $\lambda_2(\mathsf A_t) \leq \frac{\lambda_t}{1 - (d-2)\lambda_t}$, which implies $1 + (d-1)\lambda_2(\mathsf A_t) \leq \frac{2}{\eta}$ (\Cref{claim:second-eigenvalue-bound}) and hence $\psi''(t) \leq \frac{d}{2\eta}$ for all $|t| \leq \eta/2$. Finally, plugging in $t=O(\eta\alpha)$ gives the claimed bound.

\paragraph{Tightness of HDX Chernoff}
We briefly overview our tight example for \Cref{thm:chernoff-one-sided-d-vs-1} given in \Cref{prop:chernoff-tight}. In the classical Chernoff setup, one fixes a deterministic bias $p=1/2$ (a point-mass prior) and draws $X_1, \dots, X_d \sim \ber(1/2)$ independently, yielding a sum $S=\sum_i X_i$ with tail $\exp(-\Theta(d))$ corresponding to $0$-local expansion. 
In the proof of \Cref{prop:chernoff-tight}, we introduce a positive correlation between the Bernoulli random variables to simultaneously induce non-trivial local expansion and corresponding tail decay.

To introduce the positive correlation, we relax the point mass at $1/2$ into a smooth prior on $p$ and draw $X_1, \dots, X_d \sim \ber(p)$ i.i.d.\ conditioned on $p$.
We choose the beta distribution as our prior.
For $a,b>0$, the \emph{beta function} is
\[
    B(a,b)
    =
    \int_0^1 t^{a-1}(1-t)^{b-1}\,dt
    .
\]
A random variable $p\sim \btdist (a,b)$ is a continuous random
variable supported on $[0,1]$ with density
\[
    f_{a,b}(p)
    =
    \frac{1}{B(a,b)}p^{a-1}(1-p)^{b-1},
    \qquad 0<p<1.
\]
We chose the beta distribution because it has a well-known tail (\Cref{lem:symmetric-beta-tail}) and is the conjugate distribution of the Bernoulli distribution: after conditioning on some of the $X_i$'s (i.e., taking links), the remaining $ X_i$'s are still beta-distributed (see \Cref{lem:beta-bernoulli}).

The final construction is by converting this distribution to its ``corresponding'' simplicial complex as outlined in \Cref{sec:simplicial} (on page \pageref{par:partite-from-distribution}). 
We analyze its spectrum by looking at its co-dimension $2$ links and applying the trickle-down theorem. 
The links are simply weighted copies of $K_{2,2}$, and hence the analysis reduces to bounding the spectrum of a $2\times 2$ matrix.

\paragraph{HDX Hitting-Set.}

Our proof of the hitting set bound will start by taking inspiration from the classical proof of the \emph{expander} hitting-set lemma, where $\{v_1,\ldots,v_d\}$ are drawn from a walk on an expander graph. Toward this end, first observe that sequentially sampling a face $\sigma \sim \pi_d$ vertex by vertex can be viewed as taking an `up-walk' in our complex 
from $X(1)$ to $X(d)$, where each new vertex $v_k$ is drawn from the link of the $(k-1)$-face $\{v_1, \dots, v_{k-1}\}$. In this view, the expectation $\E_{\sigma \sim \pi_d}[\prod_{v \in \sigma} f(v)]$ corresponds to a \emph{tilted up-walk} that weights each step by $f(v_k)$. Concretely, defining the tilted down operator $\mathsf D_{k+1, k}^{(f)}: \mathbb{R}^{X(k+1)} \to \mathbb{R}^{X(k)}$ by
\[
    \left(\mathsf D_{k+1, k}^{(f)} g\right)(\sigma) = \E_{v \sim X_\sigma(1)}\big[ f(v)\, g(\sigma \cup \{v\}) \big]
\]
and chaining these $d-1$ steps from $X(d)$ down to $X(1)$ expresses the $d$-face expectation as an inner product on $\mathbb{R}^{X(1)}$:
\begin{equation}\label{eq:tilted-up-walk-product}
    \E_{\sigma \sim \pi_d}\left[\prod_{v \in \sigma} f(v)\right] = \left\langle f,\ \mathsf D_{2,1}^{(f)} \mathsf D_{3,2}^{(f)} \cdots \mathsf D_{d, d-1}^{(f)} \mathbf{1}_{X(d)} \right\rangle_{\pi_1}
\end{equation}
At a first glance, this expression is reminiscent of the analogous bound for \textit{expander walks}, i.e., where $\{v_1,\ldots,v_d\}$ are drawn from a length-$d$ random walk on an expander $G$ and the tilted up-walk is replaced by the tilted adjacency operator $\mathsf A_f \coloneqq \operatorname{diag}(\sqrt{f}) \mathsf A_G\operatorname{diag}(\sqrt{f})$
\[
\E_{\sigma \sim W_G(d)}\left[\prod_{v \in \sigma} f(v)\right]= \left\langle \sqrt{f},\ \mathsf A_f^{d-1} \sqrt{f} \right\rangle_{\pi_1}.
\]
The standard proof of expander hitting-set proceeds by observing that the operator norm $\|\mathsf A_f\| \leq \mu+\lambda$, and therefore the inner product is at most $\mu(\mu+\lambda)^{d-1}$. A natural first attempt to bound \Cref{eq:tilted-up-walk-product} would similarly be to bound the spectral norm of each tilted up-walk $\mathsf D_{i+1,i}^{(f)}$. Unfortunately, this fails: due to walking up a level of the complex, these operators are inherently `lazy' and have poor operator norm.

To understand this, let's take a look at the operator $\mathsf D^{(f)}_{2,1}(\mathsf D^{(f)}_{2,1})^*$, which forms a tilted version of the `up-down' walk; the random walk on $X(1)$ that, starting from a vertex $u$, moves to a random edge $\{u,v\}$, then back down to a random vertex in $\{u,v\}$. This walk splits into two parts, a \textit{lazy component}, where we return to the same vertex with probability $1/2$, and a \textit{base graph component}, where we take a step in the (non-lazy) underlying random walk with probability $1/2$. In particular, in the tilted case, writing $\mathsf A = \mathsf A_G$, one can check that
\begin{equation}\label{eq:two-step-norm}
\mathsf D^{(f)}_{2,1}(\mathsf D^{(f)}_{2,1})^* = \frac{1}{2}\operatorname{diag}(\mathsf Af^2) + \frac{1}{2}\operatorname{diag}(f) \mathsf A\operatorname{diag}(f).
\end{equation}
This first term is simply the diagonal operator on the vertices $X(1)$ which, at index $(v,v)$ records the expectation of $f^2$ around the neighbors of $v$, while the second term is a tilted version of the base graph walk. It is not hard to see the first term forces large operator norm --- taking $f$ to be the indicator of the neighborhood of some vertex $v$ one gets $\mathsf D^{(f)}_{2,1}(\mathsf D^{(f)}_{2,1})^*\mathbf{1}_v=\frac{1}{2}\mathbf{1}_v$, while $\mathbb{E}[f] \ll o_n(1)$ if $X$ is bounded-degree.

In reality, however, we should not pay this lazy factor, since we do not backtrack when drawing the face $\{v_1,\ldots,v_d\} \sim \pi_d$. Given \Cref{eq:two-step-norm}, it is therefore tempting to try to compare the inner product of the tilted up-walk just with the latter non-lazy term, i.e., the tilted walk on the base graph of $X$. In particular, one might hope to show that for any $f$
\[
\left\langle f,\ \mathsf D_{2,1}^{(f)} \mathsf D_{3,2}^{(f)} \cdots \mathsf D_{d, d-1}^{(f)} \mathbf{1}_{X(d)} \right\rangle_{\pi_1} \leq \left\langle \sqrt{f},\ \mathsf A_f^{d-1} \sqrt{f} \right\rangle_{\pi_1},
\]
comparing the product over $d$-faces to the product over length-$d$ walks on the base graph, reducing to the classic expander-walk setting.

Unfortunately, this is a bit too optimistic. Even though each edge $\{v_i,v_{i+1}\}$ of $\{v_1,\ldots,v_d\} \sim \pi_d$ is \textit{marginally} distributed as an edge in the base graph of $X$, in reality $v_{i+1}$ is chosen conditioned on the entire face. The key lemma is to show that such a comparison \textit{is} possible if we add a small lazy slack term to account for these additional correlations and consider the operator
\[
    \mathsf A_f + c\, \mathbf I, \text{ where } c = (d-2) \lambda.
\]
The key difference between this lazy random walk and usual lazy walks is that whenever the walk takes a lazy step, it collects a constant $c$ instead of the $f$-value of the current vertex; intuitively, $c$ \textit{pays} for the correlation that a newly revealed vertex of a face might have with all the previous ones when we bound the tilted up-walk by the tilted base graph walk (the latter only conditions on the immediately preceding vertex).


Accordingly, our key technical step establishes that, evaluated at $f$, the tilted up-walk is upper bounded by the lazy base graph walk: 

\begin{restatable}{lemma}{comparison}
\label{claim:bounding-top-face-with-d-dimensional-random-walk}
    Let $f: X(1) \to [0,1]$. Then
    $$\mathbb E_{\sigma \sim X(d)}\left[\prod_{v \in \sigma} f(v)\right] \leq \left\langle \sqrt{f}, \left(\mathsf A_f + (d-2) \lambda \mathbf I\right)^{d-1} \sqrt{f} \right\rangle_{\pi_1}.$$
\end{restatable}
Once the tilted up-walk is upper bounded by $\langle \sqrt{f}, (\mathsf A_f + (d-2)\lambda \mathbf I)^{d-1} \sqrt{f} \rangle_{\pi_1}$, the hitting-set bound $\mu(\mu + (d-1)\lambda)^{d-1}$ follows immediately from $\lVert \mathsf A_f \rVert \leq \mu + \lambda$. Hence, the crucial part is the proof of \Cref{claim:bounding-top-face-with-d-dimensional-random-walk}, which we now sketch.
\\
\\
\textit{Proof Overview of \Cref{claim:bounding-top-face-with-d-dimensional-random-walk}.} To compare the left-hand expectation over $X(d)$ with the right-hand inner product, we will compare their \textit{derivatives} with respect to the variables $\{f(u)\}_{u \in X(1)}$, evaluated at a minimal point. Following a beautiful observation of \cite{anari2019log},\footnote{In the language of \cite{anari2019log}, the expectation $\mathbb E_{\sigma \in X(d)} \left[\prod_{v \in \sigma} f(v)\right]$ is the (normalized) \textit{generating polynomial} of $X$ in variables $\{f(u)\}$. They observed that partial derivatives of this polynomial give the corresponding generating polynomials of the links, resulting in the celebrated connection between local-spectral expansion and geometry of polynomials.} this will allow us to induct on the links of $X$, since the left-hand partial derivative 
\begin{align*}
    \frac{\partial}{\partial f(u)} \mathbb E_{\sigma \sim X(d)} \left[\prod_{v \in \sigma} f(v)\right] = d \pi_1(u)\, \mathbb E_{\sigma \sim X_{u}(d-1)} \left[\prod_{v \in \sigma} f_u(v)\right]
\end{align*}
is simply proportional to the analogous product on the link of $u$.

To start, observe that for the base graph case ($d=2$), the left and right-hand quantities are simply equivalent, since both are simply the expectation of $f(u)f(v)$ over a random edge $\{u,v\}$ of the graph. For $d>2$, for any vertex $u \in X(1)$, applying the inductive hypothesis on dimension $(d-1)$ we may upper bound the partial derivative as 
\begin{align}
\label{eq:par_derivative_LHS}
    \frac{\partial}{\partial f(u)} \mathbb E_{\sigma \sim X(d)} \left[\prod_{v \in \sigma} f(v)\right] &\leq d\pi_1(u)\left\langle \sqrt{f_u}, \left(\mathsf A^u_{f_u} + (d-3) \lambda \mathbf I\right)^{d-2} \sqrt{f_u} \right\rangle_{\pi^u_1}\\
    &\leq d \pi_1(u)\, \mu_u (\mu_u + (d-2) \lambda )^{d-2},
\end{align}
where $\mu_u = \mathbb E_{X_u(1)}f_u$ is the expectation of $f$ inside the link of $u$.

The key is to show a corresponding \textit{lower} bound on the partial derivative of the righthand side
\begin{align}
\label{eq:definiton-Phi_d}
    \Phi_d(f) \coloneqq \left\langle \sqrt{f}, \left(\mathsf A_f + (d-2) \lambda \mathbf I\right)^{d-1} \sqrt{f} \right\rangle_{\pi_1} = \sum_{i=1}^d \binom{d-1}{i-1} ((d-2)\lambda)^{d-i} \underset{(v_1,\ldots, v_i) \sim W_X(i)}{\mathbb{E}}\left[\prod_{j=1}^i f(v_j)\right].
\end{align}
where $(v_1,\ldots,v_i) \sim W_X(i)$ denotes a random $i$-step walk on the base graph of $X$. By linearity, it suffices to lower bound the derivative of each individual walk product 
\[
W_i(f) \coloneqq \underset{(v_1,\ldots, v_i) \sim W_X(i)}{\mathbb{E}}\left[\prod_{j=1}^i f(v_j)\right]
\]
In particular, taking the partial derivative at any $f(u)$, we get the expectation over walks passing through $u$ normalized by $i\pi_1(u)$. Roughly speaking, this product picks up a factor of at least the minimum local expectation of $f$ in each step $\min_u \mathsf Af(u)$. In particular, taking $v^* = \argmin_{u: f(u)>0} \mathsf Af(u)$ to be a minimizer of the local expectation, we can lower bound the partial derivative at $v^*$ by (c.f., \Cref{lem:walk-counting})
\begin{align*}
    \frac{\partial W_i(f)}{\partial f(v^*)} \geq i \pi_1(v^*) \mu_{v^*}^{i-1}.
\end{align*}
Plugging this into \eqref{eq:definiton-Phi_d} yields
\begin{align}
\label{eq:par_derivative_RHS}
    \frac{\partial \Phi_d(f)}{\partial f(v^*)} &\geq \pi_1(v^*) (\mu_{v^*} d + (d-2)\lambda) (\mu_{v^*} + (d-2)\lambda)^{d-2}\\
    &> d \pi_1(v^*)\, \mu_{v^*} (\mu_{v^*} + (d-2) \lambda )^{d-2},
\end{align}
and comparing \eqref{eq:par_derivative_LHS} and \eqref{eq:par_derivative_RHS} at $v^*$ we see that for every $\lambda > 0$
\begin{align*}
    \frac{\partial}{\partial f(v^*)} \left(\mathbb E_{\sigma \sim X(d)}\left[\prod_{v \in \sigma} f(v)\right] - \Phi_d(f)\right) < 0~.
\end{align*}
In other words, the polynomial $G(f) \coloneqq \mathbb E_{\sigma \sim X(d)}\left[\prod_{v \in \sigma} f(v)\right] - \Phi_d(f)$ strictly decreases in the direction $f(v^*)$. We then claim that this must imply that $G(f)$ is non-positive everywhere. Else, at any positive maxima $f^*$, one could consider the function $f' = f^* - \varepsilon \mathbf{1}_{v^*}$, for sufficiently small $\varepsilon > 0$, and conclude that $G(f') > G(f^*)$ thus contradicting maximality of $f^*$.

\subsection{Related Work}\label{sec:related-work}

\paragraph{Hitting Set Bounds on HDX.}
Hitting-set bounds on HDX (sometimes called `high dimensional expander mixing lemmas') were first studied for specific constructions such as \cite{lubotzky2005explicit}'s Ramanujan complexes \cite{fox2010overlap} and early global Laplacian-based notions of high dimensional expansion \cite{parzanchevski2016isoperimetric,parzanchevski2017mixing}, and later extended to local-spectral expanders in \cite{oppenheim2020local,dikstein2019agreement,dikstein2024chernoff}. Prior methods pay an \textit{additive} error in the spectral parameter $\lambda$. By proving a stronger comparison theorem to the base-graph walk, we avoid this loss, proving a more direct analog of the classical expander hitting-set theorem. 

In application, hitting set bounds are important for distance amplification in error correcting codes \cite{jeronimo2021near,dikstein2024chernoff}, and recently played an important role in the breakthrough construction of lossless expanders \cite{hsieh2025explicita,hsieh2025explicit}. Our bounds directly imply an improved rate-distance trade-off for list-decoding HDX-based direct product codes \cite{dinur2019list,jeronimo2021near,dikstein2024chernoff,dikstein2026high}. It would be interesting to see if our techniques could help push \cite{hsieh2025explicita,hsieh2025explicit}'s constructions towards more optimal parameters.

\paragraph{Concentration on HDX.}

Concentration bounds on HDX were first studied by Dinur and Kaufman \cite{dinur2017high} as a central component in their seminal work on agreement tests on HDX. The Chebyshev type tails in \cite{dinur2017high} were improved in \cite{dikstein2024chernoff} to $\exp(-\alpha \sqrt{d})$ for any HDX up to the Trickle-Down Threshold $\frac{1}{d-1}$, and to $\exp(-\alpha^2 d)$ under strong $\exp(-\Omega(d))$- two-sided or one-sided partite expansion~\cite{dikstein2024chernoff}.
The techniques in this work are quite different from those in \cite{dikstein2024chernoff}, which relies either on the Efron-Stein inequality or on splitting the moment generating function via swap-walk expansion. In \cite{KaufmanS20}, the authors study Chernoff bounds for walks on HDX, i.e., expander-walks where the walk is on faces of an HDX. To the best of our knowledge, this setting is completely orthogonal to our work.

Chernoff bounds on HDX have played a role in the construction of low soundness agreement tests and classical PCPs \cite{dikstein2024agreement,bafna2024quasi}, fault-tolerant routing \cite{bafna2024quasi}, and quite recently in the first method for gap amplification for \textit{quantum} PCPs \cite{bafna2026gap} (with combinatorial soundness). Combined with the self-recursive nature of local-spectral expansion, such bounds are also known to imply reverse hypercontractivity \cite{dikstein2024chernoff}, as well as a host of other properties (e.g., geometric overlap, double sampling...). We refer the reader to \cite{dikstein2024chernoff} for further details.

Finally, we remark that concentration on HDX sits in a much broader line of work on concentration for dependent random variables, e.g., \cite{schmidt1989aspects,schmidt1990analysis,schmidt1995chernoff,pemmaraju2001equitable,dubhashi1996balls,PanconesiS1997,paulin2014convex,kyng2018matrix,kaufman2021scalar}. Perhaps the most related is the work of \cite{kaufman2021scalar} who prove a Chernoff bound under the notion of `$\ell_{\infty}$-independence', a variant of local-spectral expansion that bounds the closeness of all link operators from stationary in $\ell_{\infty}$-norm. This is a much stronger condition than local-spectral expansion and can only hold for dense complexes, though this strength allows \cite{kaufman2021scalar} to prove a \textit{matrix} Chernoff bound. It would be interesting to see if our approach could be extended to this more general setting.

\paragraph{Tilted Measures on HDX.}

Tilted measures are a classical tool in probability theory, and in recent years have played a central role in HDX-based advances in approximate sampling \cite{alimohammadi2021fractionally,anari2021entropic,anari2021entropic2,chen2022localization,chen2022optimal,beaglehole2023sampling,chen2023uniqueness,anari2024trickle,caputo2026factorizations,feng2026rapid}. In \cite{anari2021entropic}, the authors show that any complex $X$ which is $1$-spectrally independent under \textit{all} vertex tilts satisfies a Chernoff bound (indeed, more generally, concentration for Lipschitz functions). Later works \cite{anari2021entropic2,chen2022optimal} relax this to hold under tilts in $[0,1+\eta]$ under certain additional conditions, leading to fast mixing and concentration bounds on various classical spin systems.

We emphasize that while this may seem similar to our Hoeffding-based proof which uses expansion under tilts in $[1,1+\eta]$, the above conditions are substantially stronger. In particular, the conditions used in prior works imply what is called a (restricted) modified log-Sobolev bound, which cannot hold for sparse complexes. This is a problem for applications in codes, complexity, and pseudorandomness, where we are interested in \textit{bounded degree} complexes. To the best of our knowledge, this is the first work that exploits expansion under tilts in this setting.

\paragraph{Concurrent Work.}
In concurrent work, Bafna and Tjowasi \cite{BT26} establish roughly the same upper bounds for hitting set.
They obtain analagous concentration on HDX, along with a large-deviation (multiplicative) Chernoff bound in the small-mean regime scaling as $\frac{\mu}{\epsilon}\lambda^{\Omega(\epsilon d/i)}$, using a reduction from hitting set.
Finally, they show how to apply these sampling bounds to construct improved fault-tolerant routing protocols on HDX, and plug them into the routing-to-PCP framework of \cite{BMVY25} to obtain PCP gap-amplification and a new proof of the PCP theorem with constant gap and size $n^{\exp(O(\log^* n))}$.


\section{Preliminaries}\label{sec:prelims}

\paragraph{General Notations.} We will use $[n]$ to denote the set $\set{1,2, \dots, n}$.
For a tuple $t$, we will write $\mathsf {set}(t)$ to denote the set of elements that occur in the tuple.
For a set of sets $J$, we write $\cup J=\bigcup_{s\in J}s$.
We denote by $\lambda(\mathsf A)$ the second largest eigenvalue of an operator $\mathsf A$.
For $x\in\{0,1\}^n$, we write $|x|=\sum_i x_i$.

\subsection{Graphs and Expansion}
We will use $V(G)$ and $E(G)$ to denote the vertices and the edges of a graph $G$, respectively.
We will drop the parenthetical and simply write $V$ and $E$ when $G$ is clear from the context.
We will use $\Delta(G)$ to denote the max degree of the graph $G$.

\paragraph{Probability density over Graphs.}
We can define an arbitrary probability density $\pi_2$ over the edges of a graph.
This induces a distribution $\pi_1$ over the vertices in which we first sample an edge $\set{u,v}\sim \pi_2$ and then uniformly pick $u$ or $v$.
Note that this is the stationary distribution for the random walk on the graph.

\paragraph{Partite Graphs.}
A \emph{$k$-partite} graph is a graph such that we can decompose $V=V_1\sqcup V_2\sqcup \dots \sqcup V_k$
such that for every edge $\set{u,v}\in E$ we have $u\in V_i$ and $v\in V_j$ for $i\ne j$.
\paragraph{Expansion.}
Let $G = (V, E)$ be a graph and let $\pi_2 : E \to (0, 1]$ be a probability distribution.
Let $\mathsf A_G$ be the \emph{normalized adjacency operator}.
This operator takes as input $f : V \to \R$ and outputs $\mathsf A_Gf : V \to \R$, with 
\[
\mathsf A_Gf(v) = \frac{1}{2\pi_1(v)} \sum_{u\sim v}\pi_2(\{u,v\})f(u).
\]
The (normalized) adjacency operator is self-adjoint with respect to the inner product on $\ell_2(V) = \set{f : V \to \R}$ given by
\[
\inprod{f, g}=\sum_{v\in V}\pi_1(v)f(v)g(v).
\]
We write $\lambda(G):=\lambda(\mathsf A_G)$ for the second largest eigenvalue of the (normalized) adjacency operator.
We say that $G$ is a \emph{$\lambda$-one sided spectral expander} if $\lambda(G) \le \lambda$.

\subsection{Simplicial Complexes}
\label{sec:simplicial}
We now formally define simplicial complexes. 
\paragraph{Simplicial Complexes.}

A \emph{simplicial complex} $X$ is a downward closed set system, i.e., if $s\in X$ and $t\subseteq s$, then $t\in X$.

\begin{itemize}
    \item The sets in a simplicial complex are called \emph{faces}. The \emph{dimension} of a face $s$ is $|s|$. 
    \item The dimension of a complex is the dimension of the largest face.
    In a \emph{pure} simplicial complex, all maximal faces have the same dimension.
    Henceforth, we only talk about pure complexes and hence drop the adjective pure.
    \item $X(i)$ is the set of all the faces of dimension $i$ of $X$. In particular, we have $X(0)=\set{\emptyset}$. We will sometimes refer to $X(i)$ as the level $i$ of the complex.
    \item For convenience, typically we drop the set brackets and the tuple brackets for faces.
\end{itemize}

We will use $\Delta_n$ to denote the \emph{complete complex} on $n$ vertices, i.e., the $(n-1)$-dimensional complex with $[n]$ as the top face.
\paragraph{Partite Complexes.}
A $d$-partite simplicial complex is a $d$-dimensional simplicial complex such that one can decompose $X(1) = A_1 \sqcup \dots \sqcup A_d$ such that for every $s \in X (d)$ and $i \in \set{1,\dots, d}$ it
holds that $|s \cap A_i | = 1$.
The color of a vertex $\col (v) = i$ such that $v \in A_i$.
More generally, the color of a face $s$ is $F = \col (s) = \set{\col (v) | v \in s}$.
We denote by $X^F$, the \emph{projection} of X to $F$, the set of faces $s\in X$ with
 the color $\col(s)\subseteq F$, and for a singleton $\set{i}$ we sometimes write $X^i$ instead of $X^{\set{i}}$.
Note $X^c$ is a $|F|$-partite complex.
The set of faces $s$ with $\col(s)=F$ is denote by $X[F]$

\paragraph{Links, Underlying Graphs and Skeletons.} Let $X$ be a $d$-dimensional simplicial complex.
For $k \leq d$, the $k$-\emph{skeleton} of $X$ is the complex $X ^{\leq k} = \bigcup^k_{j=0} X(j)$.
When $k = 2$, we call this complex the \emph{underlying graph} of $X$, as it consists of the vertices and edges in $X$ (as well as the empty face).
The \emph{link} of a face $s\in X$ is the $d' = (d - |s|)$-dimensional complex
$X_s = \set{t \setminus s \ |\ t \in X, t \supseteq s}$.

\paragraph{Probability density over a simplicial complex.}
Let $X$ be a $d$-dimensional (pure) simplicial complex.
The top faces can be assigned an arbitrary probability density $\pi_d$.
The probability density $\pi_d$ induces a probability density $\pi_k$ on the $k$-dimensional faces in which we first sample $t\sim \pi_d$ and then uniformly sample a subface $s\subseteq t$. We observe that 
\[
\pi_{k}(s)=\frac{1}{\binom{d}{k}}\sum_{t\supseteq s} \pi_{d}(t).
\]
For a simplicial complex $X$ with a measure $\pi_d : X (d) \to (0, 1]$, the induced measure
$\pi_{d',X_s} : X_s (d') \to (0, 1]$ on $X_s$, for $t\in X_s(d')$, i.e., the probability $t\sim \pi_{d',X_s}$ is the probability of sampling $t\sqcup s$ from $\pi_d$ conditioned on containing $s$.
Observe that we have
\[
\pi_{d',X_s}(t)= \frac{\pi_{d}(t \sqcup s)}{\sum_{t'\supseteq s}\pi_{d}(t')}.
\]
Whenever the complex $X$ is clear we shall write $\pi_{d'}^s$ instead of $\pi_{d',X_{s}}$.



\paragraph{Partite complexes associated with a distribution.}
\label{par:partite-from-distribution}
Let $\Omega_1,\dots,\Omega_d$ be finite sets and let
$\Omega=\Omega_1\times\cdots\times\Omega_d$. Let $\mathcal D$ be a
probability distribution on $\Omega$. The associated $d$-partite
simplicial complex $X_{\mathcal D}$ is defined as follows. Its vertices
are
\[
    X_{\mathcal D}(1)
    =
    \bigsqcup_{i\in[d]} X_{\mathcal D}[i],
    \qquad
    X_{\mathcal D}[i]
    =
    \{v_{i,b}:b\in\Omega_i\},
\]
with $\col(v_{i,b})=i$ (i.e., we color each value $b\in \Omega_i$ with its coordinate $i$), and its faces are the downward closure of the
top faces
\[
    \sigma_x
    =
    \{v_{1,x_1},\dots,v_{d,x_d}\},
    \qquad x\in\operatorname{supp}(\mathcal D).
\]
Equivalently, $X_{\mathcal D}$ is the complex whose top faces are in
bijection with $\operatorname{supp}(\mathcal D)\subseteq\Omega$. Thus
a set of vertices is a face of $X_{\mathcal D}$ iff it contains at
most one vertex from each part and is contained in some $\sigma_x$ with
$x\in\operatorname{supp}(\mathcal D)$. We endow $X_{\mathcal D}$
with the top measure
\[
    \pi_d(\sigma_x)=\mu_\mathcal D(x),
    \qquad x\in\operatorname{supp}(\mathcal D).
\]
The induced lower
measures are as defined above. In particular, if $s\in X_{\mathcal D}$
has color $S=\col(s)\subseteq[d]$ and corresponds to the assignment
$b_S\in\prod_{i\in S}\Omega_i$, then
\[
    \pi_{|S|}(s)
    =
    \frac{1}{\binom{d}{|S|}}
    \Pr_{x\sim\mathcal D}[x_S=b_S],
\]
and for a vertex $v_{i,b}$,
\[
    \pi_1(v_{i,b})
    =
    \frac{1}{d}\Pr_{x\sim\mathcal D}[x_i=b].
\]
If $S=\col(s)$ and $T=[d]\setminus S$, then the link measure
satisfies
\[
    \pi_{d-|S|,s}(\sigma_{x_T}\setminus s)
    =
    \Pr_{x\sim\mathcal D}[x_T=x_T\mid x_S=b_S].
\]
An element
$x\in\operatorname{supp}(\mathcal D)$ is identified with the top face
$\sigma_x$, and a set of coordinates $S\subseteq[d]$ together with
an assignment $b_S$ is identified with the face
$s=\{v_{i,b_i}:i\in S\}$. When $X_{\mathcal D}$ is clear from
context, we write $X$ for it.




\paragraph{Local Spectral Expansion.}
The notion of local spectral expansion requires that underlying graph of each of its links is a spectral expander.
Before formally defining local spectral expansion, let us setup some notation.
We use $\lambda(X_s)$ to denote the second largest eigenvalue of the (normalized) adjacency operator of the underlying graph of $X_s$.

\begin{definition}[Local Spectral Expansion {\cite{kaufman2016isoperimetric,oppenheim2018local}}]
\label{def:local-spectral-expansion}
Let $X$ be a $d$-dimensional simplicial complex and let $\lambda \in (0, 1)$.
$X$ is a $\lambda$-one sided local spectral expander if for every $s \in X ^{\leq d-2}$ it holds that $\lambda(X_s) \leq \lambda$.
\end{definition}
\begin{remark}
In the literature, the term \emph{high-dimensional expander} is also sometimes used to mean local spectral expanders. 
\end{remark}

\begin{theorem}[Trickle Down Theorem \cite{oppenheim2018local}]
\label{thm:trickle-down}
Let $X$ be a $d$-dimensional simplicial complex such that the underlying graph of every link is connected and for every $s\in X(d-2)$, the link $X_s$ is a one-sided $\lambda$-expander where $\lambda < \frac{1}{d-1}$.
Then X is a $\mu$-local spectral expander, where $\mu=\frac{\lambda}{1-(d-2)\lambda}$.
\end{theorem}

As a consequence of the trickle-down theorem, it suffices to work with complexes with a bounded expansion only on the links of the $d-2$-faces. 
\begin{definition}[Top-Link Expander]
Let $X$ be a $d$-dimensional simplicial complex and let $\lambda \in [0, 1)$.
$X$ is a $\lambda$-top-link expander if for every $s \in X(d-2)$ it holds that $\lambda(X_s) \leq \lambda$
and the underlying graph of every link (including the whole complex) is connected.
\end{definition}

\paragraph{Swap Walks.}
Let $X$ be a $d$-dimensional simplicial complex.
Let $i, j$ be so that $i + j \leq  d$.
The swap walk $\mathsf S_{i,j} = \mathsf S_{i,j}(X)$ is the bipartite adjacency operator of the graph $(X(i), X(j), E)$,
where an edge $\set{s_i, s_j}$ is chosen in this graph by first selecting a face $t \sim \pi_{i + j}$,
and then partitioning it to $t= s_i \sqcup s_j$ where $s_i \in X(i)$ and $s_j \in X(j)$.
This walk was defined and studied independently by \cite{alev2019approximating} and \cite{dikstein2019agreement}.


We now record the following result about the expansion of swap-walks in $\lambda$-two-sided local spectral expanders.
\begin{theorem}[{\cite[Lemma 3.3]{gur2021hypercontractivity}}]
\label{thm:prod-swap-expansion}
    Let $X$ be a $k$-dimensional $\lambda$-two-sided local spectral expander and $\ell_1, \ell_2 \in [k]$ such that $\ell_1 + \ell_2 \leq k$.
    Then, it holds that
    $$\lambda(\mathsf S_{\ell_1, \ell_2}) \leq \sqrt{\ell_1 \ell_2}\, \lambda~.$$
\end{theorem}


\subsection{The Beta Distribution}
\label{sec:beta-prelim}
For $a,b>0$, the \emph{beta function} is
\[
    B(a,b)
    =
    \int_0^1 t^{a-1}(1-t)^{b-1}\,dt
    .
\]
A random variable $p\sim \btdist (a,b)$ is a continuous random
variable supported on $[0,1]$ with density
\[
    f_{a,b}(p)
    =
    \frac{1}{B(a,b)}p^{a-1}(1-p)^{b-1},
    \qquad 0<p<1.
\]
Note that if $p\sim \btdist(a,b)$, then $\mathbb E[p]=a/(a+b)$.
In the symmetric case $a=b$, both $p$ and $1-p$ have the 
same distribution and $\mathbb E[p]=1/2$.

The Beta distribution arises naturally as the distribution for an unknown bias $p$ of a coin.
For instance, if we have a coin with no information about the bias $p$, we may take $p\sim \mathrm{Unif}[0,1]=\btdist(1,1)$.
Then, after observing $a-1$ heads and $b-1$ tails, we will get the posterior distribution for $p$ to be $\btdist(a,b)$.

More generally, the key property of this distribution is that $\mathrm{Beta}(a,b)$ is the \emph{conjugate
prior} for the Bernoulli/binomial model.
Namely, if we first draw $p\sim \mathrm{Beta}(a,b)$ and then, conditional on $p$,
draw $X_1,\dots,X_n$ i.i.d. from $\mathrm{Ber}(p)$, then  for any $x\in \{0,1\}^n$,
conditioning on $X=x$, we get
$p\sim\mathrm{Beta}\Bigl(a+\sum_i x_i,\; b+n-\sum_i x_i\Bigr)$.

\begin{lemma}[Beta--Bernoulli strings]
\label{lem:beta-bernoulli}
Let $p\sim \mathrm{Beta}(a,b)$, and conditional on $p$, let
$X_1,\dots,X_n$ be i.i.d. $\mathrm{Ber}(p)$. 

\begin{enumerate}
    \item  Then, we have
\[
    \Pr[X=x]
    =
    \frac{B(a+|x|,b+n-|x|)}{B(a,b)}.
\]
    \item More generally, for $S\subseteq [n]$ and $b_S\in\{0,1\}^S$, with
$\ell=|b_S|$, one has
\[
    \Pr[X_S=b_S]
    =
    \frac{B(a+\ell,b+|S|-\ell)}{B(a,b)}.
\]
    \item Consequently, for $x\in\{0,1\}^n$ with $|x|=k$ and $x_S=b_S$,
\[
    \Pr[X=x\mid X_S=b_S]
    =
    \frac{B(a+k,b+n-k)}
         {B(a+\ell,b+|S|-\ell)}.
\]
\end{enumerate}
\end{lemma}

\begin{proof}
The first equation follows by integrating over $p$:
\[
    \Pr[X=x]
    =
    \int_0^1 \frac{p^{a-1}(1-p)^{b-1}}{B(a,b)}
    p^{|x|}(1-p)^{n-|x|}\,dp
    =
    \frac{B(a+|x|,b+n-|x|)}{B(a,b)}.
\]
The conditional formula follows by applying the same computation to the
posterior
\[
    p\mid X_S=b_S
    \sim
    \mathrm{Beta}(a+\ell,b+|S|-\ell),
\]
which is the conjugacy property stated above.
\end{proof}

We shall also use the following elementary anti-concentration bound for the symmetric
Beta distribution (see, e.g., \cite[Lemma 6]{steinke2017tight}).
\begin{lemma}[Symmetric Beta Anti-Concentration]
\label{lem:symmetric-beta-tail}
If \(p\sim \mathrm{Beta}(a,a)\), then
\[
    \Pr\!\left[p\ge \frac34\right]
    \ge
    \frac18 e^{-a}.
\]
\end{lemma}

\begin{proof}[Proof sketch]
The density is proportional to \([p(1-p)]^{a-1}\). A direct integral
estimate on \([3/4,1]\) gives the stated lower bound.
\end{proof}


\section{HDX-Chernoff}
In this section we prove the HDX-Chernoff bound and its generalized corollary for functions of $i$-sets. 


\hdxChernoff*

\dviSampling*


\begin{proof}[Proof of \Cref{thm:chernoff-one-sided-d-vs-1}]
    We derive the bound for the upper tail and note that the lower tail can be obtained by considering $1-f$. 
    
    Let $F(\sigma)=\sum\limits_{v \in \sigma}f(v)$, and recall from the overview by Hoeffding's method it suffices to bound the second derivative of the log-MGF of $F$
    \[
    \psi''(t) = \var_{\pi_{d,t}}(F),
    \]
    where $\pi_{d,t}$ is the \textit{exponentially tilted measure} on $X$ induced by $F$
    \begin{align*}
        \pi_{d,t}(\sigma) = \frac{1}{\mathbb E_{\pi_d}[\exp(t F(\sigma))]}\cdot\pi_d(\sigma) \exp(t F(\sigma)),\quad\text{ for any } \sigma \in X(d).
    \end{align*}
    For any $k < d$, let $\pi_{k,t}$ denote the measure induced by $\pi_{d,t}$ on $X(k)$, and let $\mathsf A_t$ be the random-walk operator on the underlying graph of $X$ with induced edge weights $\pi_{2,t}$.

    Since $F(\sigma)=\sum\limits_{v \in \sigma}f(v)$ and $\pi_{1,t}$ is given by sampling a random top-face, then a uniformly random vertex, we may relate the variance of $F$ on $\pi_{d,t}$ to the variance of $f$ on $\pi_{1,t}$ plus a cross-term controlled by the tilted $1$-skeleton. Namely, setting $h = f - \mathbb E_{\pi_{1,t}} f$, we have the following standard bound (see, e.g., \cite{kaufman2020local,anari2021entropic,chen2022localization,alev2025expanderizing}) which we prove for completeness in \Cref{app:oproofs}.
    \begin{restatable}{claim}{varclaim}\label{claim:var-d-to-1}
        $\var_{\pi_{d,t}}(F) = d\, \var_{\pi_{1,t}}(f) + d(d-1)\, \langle h, \mathsf A_t h \rangle_{\pi_{1,t}}$
    \end{restatable}
    
    Now, since $h$ is orthogonal to the constant function and $\langle h, h \rangle_{\pi_{1,t}} = \var_{\pi_{1,t}}(f)$, we get
    \begin{align*}
        \var_{\pi_{d,t}}(F) &\leq d \big(1 + (d-1)\lambda_2(\mathsf A_t) \big) \var_{\pi_{1,t}}(f) \\
        &\leq d \big(1 + (d-1)\lambda_2(\mathsf A_t) \big)/4 \tag{$f \in [0,1]$, hence $\var(f) \leq 1/4$} 
    \end{align*}

    The final step is therefore to argue that top-link expansion $\frac{1-\eta}{d-1}$ suffices to prove a bound on this quantity, namely
    \begin{claim}
    \label{claim:second-eigenvalue-bound}
        For any $t \in \mathbb R$ such that $|t| \leq \eta/2$, it holds that $1 + (d-1) \lambda_2(\mathsf A_t) \leq \frac{2}{\eta}$.
    \end{claim}

    Let's complete the proof assuming the claim. We have $\var_{\pi_{d,t}}(F) \leq \frac{d}{2 \eta}$.
    Recall that for the log-moment generating function $\psi(t) \coloneqq \log \E_{\pi_{d}} \exp \left(t(F - \E_{\pi_{d}} F)\right)$, it holds that $\psi''(t) = \var_{\pi_{d,t}}(F)$.
    Consequently, we have, for $|t| \leq \eta/2$,
    \begin{align*}
        \psi''(t) \leq \frac{d}{2 \eta}~.
    \end{align*}
    and applying the standard log-mgf method to derive the concentration yields the theorem.
    In particular, as $\psi(0) = \psi'(0) = 0$, by Taylor's Theorem for some $\theta \in [0,1]$ we get the following for $|t| \leq \eta/2$:
    \begin{align}
    \label{eq:log-mgf-bound-quadratic}
        \psi(t) = \frac{1}{2}t^2 \psi''(\theta t) \leq \frac{d t^2}{4 \eta}~.
    \end{align}
    Finally, applying Markov bound on $\exp(t(F-\E_{\pi_{d}} F))$ with $t=\alpha\eta/2$, 
    we get that for any $\alpha\in (0,1]$ we have 
    \begin{align*}
        \Pr_{\sigma \sim X(d)}\left[F(\sigma) - \E_{X(d)} [F] \geq \alpha d \right] \leq \exp\left(-\frac{\eta}{4}\alpha^2 d\right). 
    \end{align*}
\end{proof}

To prove \Cref{claim:second-eigenvalue-bound}, we need the following lemma that relates the random walk operator of a connected weighted graph with that of the tilted measure on the graph.

\begin{restatable}{lemma}{walkTiltedMeasure}
\label{lem:random-walk-tilted-measure}
    For any graph $G=(V,E,w)$, with random walk matrix $\mathsf S$ such that $\lambda \geq \lambda_2(\mathsf S)$ for some $\lambda\geq 0$, let $G'=(V,E,w')$ be a graph satisfying $w'(\{u,v\}) = w(\{u,v\})g(u) g(v)$ for some $g:V \to \R_+$. Let the random walk matrix of $G'$ be $\mathsf S'$. Then, it holds that
    \begin{align*}
        \lambda_2(\mathsf S') \leq \frac{\max_{u \in V} g(u)}{\min_{v \in V} g(v)} \cdot \lambda~.
    \end{align*}
\end{restatable}

The proof of \Cref{lem:random-walk-tilted-measure} is a standard spectral calculation and is deferred to \Cref{app:oproofs}. With this in hand, the proof of \Cref{claim:second-eigenvalue-bound} now follows as an almost immediate corollary of the Trickle-Down Theorem.

\begin{proof}[Proof of \Cref{claim:second-eigenvalue-bound}]
    The proof is via instantiation of \Cref{lem:random-walk-tilted-measure} on the tilted measure for co-dimension $2$ links, followed by an application of the trickle-down theorem (\Cref{thm:trickle-down}).
    Consider the link $X_\sigma$ of a co-dimension 2 face $\sigma \in X(d-2)$.
    Note that under the tilted measure, $\pi^\sigma_{2,t}(\{u,v\}) \propto \pi^\sigma_2(\{u,v\}) e^{t f(u)} e^{t f(v)}$. Thus we can bound the second eigenvalue of the walk operator on the underlying graph of $X_\sigma$ with tilted measure $\pi^\sigma_{2,t}$ as
    \begin{align*}
        \lambda_2(\mathsf A^\sigma_t) \leq \frac{\max_{u \in X(1)} e^{t f(u)}}{\min_{v \in X(1)} e^{t f(v)}} \lambda_2(\mathsf A^\sigma) \leq e^{|t|} \frac{(1 - \eta)}{d-1} =: \delta_t,
    \end{align*}
    where the first inequality is by \Cref{lem:random-walk-tilted-measure}. Since tilting $\pi_d$ does not change connectivity in any of the links of $X$,\footnote{Tilts only change weights by positive weights (since $e^{tf} > 0$), the underlying hypergraph structure remains the same.} and, by our assumption on $t$, $\delta_t < \frac{1}{d-1}$, we may apply the trickle-down theorem to bound the expansion of the walk operator of $X$'s $1$-skeleton under the tilted measure by
    \begin{align*}
        \lambda_2(\mathsf A_t) \leq \frac{\delta_t}{1 - (d-2)\delta_t}.
    \end{align*}
    Finally, this gives us
    \begin{align*}
        1 + (d-1) \lambda_2(\mathsf A_t) \leq \frac{1 + \delta_t}{1 - (d-2)\delta_t} \leq \frac{1}{1 - (d-1)\delta_t} \leq \frac{1}{1 - (1-\eta) e^{\eta/2}} \leq \frac{2}{\eta},
    \end{align*}
    where the last inequality follows from $e^x \leq 1/(1-x)$ and $1 - x \leq (1 - x/2)^2$ for $x \in [0,1)$.
\end{proof}

\subsection{Proof of {\Cref{cor:chernoff-one-sided-d-vs-i}}}

The proof closely follows the ideas of \cite{dikstein2024chernoff} except a key application of conditional Jensen's inequality, which allows us to obtain tight parameters. Similar to \cite{dikstein2024chernoff}, we start by defining the faces complex \cite{dikstein2024agreement} of $X$ as follows.

\begin{definition}[Faces Complex]
    Given a $d$-dimensional simplicial complex $X$, we define the faces complex $F_X^{(i)}$, for $i \in [d]$, as the simplicial complex whose vertices are the faces in $X(i)$ and whose top faces are given by
    \begin{align*}
        F_X^{(i)}\left(\left\lfloor \frac{d}{i} \right\rfloor \right) \coloneqq \left\{\{s_1, \ldots, s_{\left\lfloor {d}/{i} \right\rfloor} \} \bigg\vert \bigsqcup_{j=1}^{\lfloor d/i \rfloor} s_j \in X \right\},
    \end{align*}
    and the weight of a top face is proportional to the weight of the union of its vertices in $X$.
\end{definition}

For our proof, we will consider the $m \coloneqq \lfloor \frac{d}{4i} \rfloor$-skeleton of the faces complex $F_X^{(i)}$. For notational convenience, we will denote this simplicial complex by $Y$. Note that the bound in \Cref{cor:chernoff-one-sided-d-vs-i} is vacuous for $\eta \alpha^2 d/i \leq (96/7) \log 5 \leq 22.5$. Therefore, we will only consider cases where $\eta d/i \geq 16$. Since $\eta \leq 1$, this implies that $\lfloor d/4i \rfloor \geq 4$.

In the following lemma, we record that $Y$ is a top link expander with sufficient parameters. The proof is standard via expansion of the swap walks and is deferred till \Cref{app:oproofs}.

\begin{restatable}{lemma}{facesComplexExpansion}
\label{claim:disjoint-face-complex-expansion}
    There exists $\theta\in(0,1]$ such that $Y$ is a $\frac{1-\theta}{m-1}$-top link expander and $\theta m\geq(\frac{\eta d}{i} - 4)/6$.
\end{restatable}
With this lemma, we now state the proof of \Cref{cor:chernoff-one-sided-d-vs-i}.

\begin{proof}[Proof of \Cref{cor:chernoff-one-sided-d-vs-i}]
    We derive the bound for the upper tail and note that the lower tail can be obtained by considering $1-f$. Consider the complex $Y$ defined above. Clearly, $f$ is a function on the vertices of $Y$, which is a $\frac{1 - \theta}{m - 1}$-top-link expander as established by \Cref{claim:disjoint-face-complex-expansion}. We define $F: Y(m) \to \mathbb R$, as follows: for any top-face $\{T_1, \ldots, T_m \}$ of $Y$, $F(\{T_1, \ldots, T_m\}) = \sum_{j=1}^m f(T_j)$. Note that $T_j$'s have the same marginal as a face in $X(i)$, so that $\mathbb E_{Y(m)}[F] = m \mathbb E_{X(i)}[f] = m \mu$. Therefore, similar to \eqref{eq:log-mgf-bound-quadratic} in the proof of \Cref{thm:chernoff-one-sided-d-vs-1}, we have for the complex $Y$,
    \begin{align}
    \label{eq:mgf-bound-faces-complex}
        \log \mathbb E_{\sigma \in Y(m)} \left[\exp\left(t(F(\sigma) - m \mu)\right)\right] \leq \frac{m t^2}{4 \theta}, \qquad |t| \leq \frac{\theta}{2}.
    \end{align}
    Note that given $s \in X(d)$, each $T \in Y(1)$ such that $T \subseteq s$ is a uniformly random $i$-subset of $s$. Hence, 
    $$\mathbb E_{\{T_1, \ldots, T_m\} \in Y(m)}[F(\{T_1, \ldots, T_m\}) \mid \sqcup_j T_j \subseteq s] = m\, \mathbb E_{\tau \in X(i)}[f(\tau) \mid \tau \subset s].$$
    Therefore, by conditional Jensen's inequality,
    \begin{align*}
        \mathbb E_{s \in X(d)}\left[\exp\left(tm (\mathbb E_{\tau \in X(i)}[f(\tau) \mid \tau \subset s] - \mu)\right)\right] &= \mathbb E_{s \in X(d)} \left[\exp\left(\mathbb E_{\tau \in Y(m)} \left[t(F(\tau) - m \mu) \mid \tau \subseteq s\right]\right)\right] \\
        &\leq \mathbb E_{s \in X(d)} \left[\mathbb E_{\tau \in Y(m)} \left[\exp\left(t(F(\tau) - m \mu)\right) \mid \tau \subseteq s\right]\right] \\
        &= \mathbb E_{\tau \in Y(m)}[\exp(t(F(\tau) - m \mu))] \\
        &\leq \exp\left(\frac{mt^2}{4 \theta}\right) . \tag{via \eqref{eq:mgf-bound-faces-complex}}
    \end{align*}
    Finally, by exponential Markov's inequality, and choosing $t = \alpha \theta/2$, we have
    \begin{align*}
        \Pr_{s \in X(d)}\left[ \mathbb E_{\tau \subset s}[f(\tau)]-\mu>\alpha \right]
        &\leq
        \exp\left(-tm\alpha+\frac{mt^2}{4\theta}\right)\\
        &=
        \exp\left(-\frac{7}{16}\theta m\alpha^2\right)\\
        &\leq
        \exp\left(-\frac{7}{96}\left(\frac{\eta d}{i}-4\right)\alpha^2\right) \\
        &\leq 5 \exp \left(-\frac{7}{96} \eta \alpha^2 \frac{d}{i}\right)
    \end{align*}
    as desired.
\end{proof}


\subsection{Tightness of HDX-Chernoff}
In this section, we show a tight example for \Cref{thm:chernoff-one-sided-d-vs-1} in \Cref{prop:chernoff-tight} by using the complex corresponding to the beta-binomial distribution.



\chernoffTight*
\begin{proof}
The construction is the simplicial complex $X$ corresponding to a distribution $\mathcal D$ on the Boolean hypercube.
Recall that we define a simplicial complex corresponding to a distribution $\mathcal D$ to be a complex whose each face $\sigma_x$ encodes a value that can be sampled from $x\in \operatorname{supp}(\mathcal D)$ weighted by $\mu_{\mathcal D}(\sigma_x)$.\\
\textbf{Construction:}
Take $a=\frac{(d-1)\eta}{2(1-\eta)}$.
Consider the distribution $\mathcal D$ on the $d$-dimensional Boolean hypercube $\{0,1\}^d$,
where we sample a string as follows:
\begin{enumerate}
    \item Choose a `bias' $p\sim \btdist(a,a)$.
    \item Draw $x_1, x_2, \dots, x_d$ from $\ber(p)$, and output $x=(x_1,\dots, x_d)$.
\end{enumerate}
Let $X$ be the complex corresponding to the distribution $\mathcal D$.
Note that for any string $x\in \{0,1\}^d$ with hamming weight $|x|=k$, the probability
\[
    \mu_{\mathcal D}(x)=\frac{B(a+k,a+d-k)}{B(a,a)}>0.
\]
This means $X$ is complete multipartite (with appropriate weights).
Note that $\Pr[x_i=b]=\frac{1}{2}$ for any $b\in \{0,1\}$ and $i\in[d]$, hence all vertices $(i, b)\in X(1)$ have equal weights.
 
Now, fix any set of coordinates $S\subseteq [d]$ and assignment $b_S\in \{0,1\}^S$ with $|b_S|=\ell$ to the coordinates $S$.
For any $x\in \{0,1\}^d$ with $|x|=k$ and $x_S=b_S$ by \Cref{lem:beta-bernoulli} the conditional weight is
\begin{equation}
\label{eq:Dconditional}
    \mu_{\mathcal D | x_S=b_S}(x)=\frac{B(a+k,a+d-k)}{B(a+\ell,a+|S|-\ell)}.
\end{equation}

\textbf{Top Link Expansion:} Let $S=[d]\setminus \{i,j\}$ for two distinct coordinates $i\ne j$.
Without loss of generality, assume $i=1,j=2$ and let $\mathcal D'$ be the distribution obtained from conditioning $\mathcal D$ by $x_S=b_S$.
Then, we get the following from \cref{eq:Dconditional}:
\begin{align*}
\Pr_{\mathcal D'}[x_1=1|x_2=0]=\frac{a+\ell}{2a+d-1}, && \Pr_{\mathcal D'}[x_1=0|x_2=0]=\frac{a+d-\ell-1}{2a+d-1},\\
\Pr_{\mathcal D'}[x_1=1|x_2=1]=\frac{a+\ell+1}{2a+d-1}, && \Pr_{\mathcal D'}[x_1=0|x_2=1]=\frac{a+d-\ell-2}{2a+d-1}.
\end{align*}
This means the random-walk matrix for the walk from coordinate $2$ to $1$ on the link of $X$ corresponding to $x_S=b_S$ is
\[
\begin{bmatrix}
\dfrac{a+\ell}{2a+d-1}&\dfrac{a+d-\ell-1}{2a+d-1}\\[1.2em]
\dfrac{a+\ell+1}{2a+d-1}&\dfrac{a+d-\ell-2}{2a+d-1}
\end{bmatrix},
\]
and has eigenvalues $1, -1, \frac{1}{2a+d-1}, -\frac{1}{2a+d-1}$.
Hence, for our particular choice of $a=\frac{(d-1)\eta}{2(1-\eta)}$ the top-links have expansion $\frac{1-\eta}{d-1}$.

\noindent \textbf{The count function:} Now, consider the set of vertices $A=\{(i,1)\ |\  i\in [d]\}$
and the count function $F(\sigma_x)=|\sigma_x\cap A|=\sum_i x_i$ on $X(d)$ which simply measures the number of $1$'s in a string sampled from $\mathcal D$.
Note that $F(\{v_1,v_2, \dots, v_d\})=\sum_i f(v_i)$,
where $f:X(1)\to [0,1]$ is the indicator for the set $A$.

\noindent \textbf{The expectation:} The expectation of $F$ can be directly computed as:
\[
    \E[F]=\underset{x\sim \mathcal D}{\E} \left[\sum_i x_i\right] = d/2.
\]

\noindent \textbf{The anti-concentration:}
First, when $\eta\geq 1/2$, we have
\begin{align*}
    \underset{\sigma\sim \pi_d}{\Pr}[F(\sigma)-d/2\geq d/8]= \underset{x\sim \mathcal D}{\Pr}\left [\sum_i x_i-d/2\geq d/8 \right] &\geq \underset{x\sim \mathcal D}{\Pr}\left [\sum_ix_i=d \right]\\
    &= \E[p^d]\\
    &\geq (\E [p])^d=2^{-d}&\text{(Jensen's Inequality)}\\
    &\geq e^{-2\eta d}
\end{align*}
When $\eta < 1/2$, we note that by \Cref{lem:symmetric-beta-tail} for any $a>0$, 
\[
\Pr\left [p\geq \frac{3}{4}\right]\geq \frac{1}{8}e^{-a}.
\]
Conditioning on $p\geq 3/4$, the expected number of zeroes is at most $d/4$.
Therefore, by Markov's inequality we get
\[
\Pr\left[F\geq \frac{5d}{8} \,\bigg\vert\, p\geq \frac{3}{4}\right]\geq 1-\frac{d/4}{3d/8}=\frac{1}{3}.
\]
When $\eta\leq \frac{1}{2}$ we have $a\leq \eta d$. 
Hence, we get
\[
    \Pr\left[F-\frac{d}{2}\geq \frac{d}{8}\right]\geq \frac{1}{24}e^{-a}\geq \frac{1}{24}e^{-2\eta d}.
\]
\end{proof}

\section{HDX Hitting-Set}

We now recall and prove our hitting-set bound for one-sided local-spectral expanders.
For a set of vertices $A\subseteq X(1)$ of measure $\mu$, if $d$ vertices were sampled independently from $\pi_1$ to get a set $\sigma$, the probability $\sigma$ lands entirely inside $A$ is simply $\mu^d$.
The hitting-set bound (\Cref{thm:hitting}) shows that on a $d$-dimensional one-sided $\lambda$-local-spectral expander, the probability that a face sampled instead as $\sigma\sim \pi_d$ lands inside $A$ is at most $\mu(\mu + (d-1)\lambda)^{d-1}$.

\hittingset*

Recall from the overview the key step to proving \Cref{thm:hitting} is the following comparison bound between the expected product over $d$-faces, and the (shifted) expected product over walks on the $1$-skeleton of $X$.

\comparison*

We first prove the main statement assuming the lemma.

\begin{proof}[Proof of \Cref{thm:hitting}]
    Given the function $f$, let us define the `tilted' operator $\mathsf A_f = \operatorname{diag}(f)^{1/2} \mathsf A \operatorname{diag}(f)^{1/2}$. Firstly, note that for any $g: X(1) \to \mathbb R$,
    \begin{align*}
        \left\lvert \langle g, \mathsf A_f g \rangle_{\pi_1} \right\rvert &\leq \langle \lvert g \rvert, \mathsf A_f \lvert g \rvert \rangle_{\pi_1} \tag{$\mathsf A_f$ is non-negative} \\
        &\leq \left(\mathbb E_{\pi_1}\left[\sqrt{f}\, |g| \right]\right)^2 + \lambda_2(\mathsf A) \mathbb E_{\pi_1}\left[f g^2\right] \\
        &\leq \mathbb E_{\pi_1}[f] \cdot \mathbb E_{\pi_1}[g^2] + \lambda \mathbb E_{\pi_1}[g^2] \tag{Cauchy-Schwarz; $f \in [0,1]$} \\
        &= (\mu + \lambda) \lVert g \rVert_{2}^2.
    \end{align*}
    Hence, we have $\lVert \mathsf A_f \rVert \leq \mu + \lambda$.
    The final step is to apply \Cref{claim:bounding-top-face-with-d-dimensional-random-walk}. In particular, we have,
    \begin{align*}
        \mathbb E_{\sigma \sim X(d)}\left[\prod_{v \in \sigma} f(v)\right] &\leq \left\langle \sqrt{f}, \left(\mathsf A_f + (d-2) \lambda \mathbf I\right)^{d-1} \sqrt{f} \right\rangle_{\pi_1} \tag{\Cref{claim:bounding-top-face-with-d-dimensional-random-walk}} \\
        &\leq \lVert \sqrt{f} \rVert^2_2 \left\lVert\left(\mathsf A_f  + (d-2) \lambda \mathbf I\right)^{d-1} \right\rVert\\
        &\leq \lVert \sqrt{f} \rVert^2_2 \left(\lVert \mathsf A_f \rVert + (d-2) \lambda \right)^{d-1}\\
        &\leq \mu \left(\mu + \lambda + (d-2) \lambda\right)^{d-1} \\
        &= \mu (\mu + (d-1) \lambda)^{d-1}~.
    \end{align*}
    This concludes the proof of the theorem.
\end{proof}

Thus the main work is really in proving our comparison lemma, \Cref{claim:bounding-top-face-with-d-dimensional-random-walk}. Recall that our proof technique works by comparing the derivatives of these quantities. Towards this, we first establish the following lemma that lower bounds the derivative of walk expectation on the $1$-skeleton. In particular, we bound the expected product of $f$ over $k$ steps of tilted walk $\mathsf A_f$ that passes through $v^*$, where $v^* = \argmin_{u \in X(1): f(u) > 0} (\mathsf A f)(u)$ is a minimizer of the local neighborhood density of $f$, by $\mu_{v^*} = (\mathsf A f)(v^*)$.

\begin{lemma}
\label{lem:walk-counting}
    For any simplicial complex $X$ with distribution $\pi$, and non-zero function $f$, let $W_k(f)$, $v^*$ and $\mu_{v^*}$ be defined above. Then,
    \begin{align*}
        \frac{\partial W_k(f)}{\partial f(v^*)} \geq k \pi_1(v^*) \mu_{v^*}^{k-1}.
    \end{align*}
\end{lemma}

\begin{proof}[Proof of \Cref{lem:walk-counting}]
    Viewing $W_k(f)$ as a polynomial in variables $\{f(u)\}_{u \in X(1)}$, upon differentiating, we obtain
    \begin{align*}
        \frac{\partial W_k(f)}{\partial f(v^*)} &= \sum_{i=1}^k \Pr [V_i = v^*]\cdot \mathbb E \left[\prod_{j\neq i} f(V_j)\, \bigg\vert\, V_i = v^* \right].
    \end{align*}
    Note that the above expression correctly counts multiple occurrences of $v^*$ as well. Next, observe that conditioned on $V_i = v^*$, $V_1, \ldots, V_{i-1}$ are independent of $V_{i+1},\ldots, V_k$ due to the Markov property of random walks. Therefore,
    \begin{align*}
        \frac{\partial W_k(f)}{\partial f(v^*)} &= \sum_{i=1}^k \Pr [V_i = v^*]\cdot \mathbb E \left[\prod_{j < i} f(V_j)\, \bigg\vert\, V_i = v^* \right] \cdot \mathbb E \left[\prod_{j > i} f(V_j)\, \bigg\vert\, V_i = v^* \right].
    \end{align*}
    Next, we make the following claim.
    \begin{claim}
    \label{claim:prod-rw-bounded-by-qT}
        For any $u \in X(1)$ with $f(u) > 0$, and $T \in \mathbb N$, it holds that $\mathbb E\left[\prod_{t=1}^T f(V_t) \mid V_0 = u\right] \geq \mu_{v^*}^T$.
    \end{claim}
    
    Next, note that since the random walk started from the stationary distribution $\pi_1$, we have $\Pr[V_i = v^*] = \pi_1(v^*)$. Furthermore, by reversibility of random walk, conditioned on $V_i = v^*$, the walk $V_1, \ldots, V_{i-1}$ can be viewed as starting from $v^*$ and taking $i-1$ steps. Combining these observations, the fact that by definition $f(v^*) > 0$, and \Cref{claim:prod-rw-bounded-by-qT}, we have $\mathbb E[\prod_{j < i} f(V_j) \mid V_i = v^*] \geq \mu_{v^*}^{i-1}$, and similarly, $\mathbb E[\prod_{j>i} f(V_j) \mid V_i = v^*] \geq \mu_{v^*}^{k-i}$. Overall, we have
    \begin{align*}
        \frac{\partial W_k(f)}{\partial f(v^*)} &\geq k \pi_1(v^*) \mu_{v^*}^{k-1},
    \end{align*}
    which completes the proof of the lemma.
\end{proof}

\begin{proof}[Proof of \Cref{claim:prod-rw-bounded-by-qT}]
    We prove this by induction on $T$. For the base case $T=1$, for any $u \in X(1)$ with $f(u) > 0$, we have $\mathbb E[\prod_{t \in [T]} f(V_t) \mid V_0 = u] = \mathbb E[f(V_1) \mid V_0 = u] = (\mathsf A f)(u) \geq \mu_{v^*}$, where the last inequality is by definition of $\mu_{v^*}$. Suppose the claim holds upto some $T \geq 1$. Note that for any $u \in X(1)$ with $f(u) > 0$,
    \begin{align*}
        \mathbb E\left[\prod_{t \in [T+1]} f(V_t)\, \bigg\vert\, V_0 = u\right] &= \sum_{w \in X(1)} \mathsf A(u, w) f(w)\ \mathbb E\left[\prod_{t \in [T]} f(V_t) \, \bigg\vert\, V_0 = w\right] \\
        &= \sum_{w \in X(1): f(w) > 0} \mathsf A(u, w) f(w)\ \mathbb E\left[\prod_{t \in [T]} f(V_t) \, \bigg\vert\, V_0 = w\right] \\
        &\geq \sum_{w \in X(1): f(w) > 0} \mathsf A(u,w) f(w)\, \mu_{v^*}^T \tag{Induction hypothesis} \\
        &= \mu_{v^*}^T (\mathsf A f)(u) \\
        &\geq \mu_{v^*}^{T+1}. \tag{$(\mathsf A f)(u) \geq \mu_{v^*}$ since $f(u) > 0$}
    \end{align*}
    Hence the claim stands proved.
\end{proof}

Recall that $\Phi_d(f) \coloneqq \left\langle \sqrt{f}, \left(\mathsf A_f + (d-2) \lambda \mathbf I\right)^{d-1} \sqrt{f} \right\rangle_{\pi_1}.$ In the following lemma, we establish that $\Phi_d(f)$ is indeed a polynomial in $f$ (as laid out in the proof overview) and moreover, the growth of this polynomial in the direction of $f(v^*)$ is positively bounded away from $0$. Note that the quantity $\partial \Phi_d(f)/\partial f(v^*)$ measures the expected product of $f$ along the $d-1$ step \textit{lazy} random walk $\mathsf A_f + (d-2)\lambda \mathbf I$ that passes through $v^*$ at some point of the walk.

\begin{lemma}
\label{lem:Phi_d_increases_in_f(v*)}
    Let $\Phi_d(f)$, $v^*$ and $\mu_{v^*}$ be as defined above. Then, it holds that $\Phi_d(f)$ is a polynomial in $\{f(v)\}_{v \in X(1)}$, and
    \begin{align*}
        \frac{\partial \Phi_d(f)}{\partial f(v^*)} \geq \pi_1(v^*) (\mu_{v^*} d + (d-2)\lambda) (\mu_{v^*} + (d-2)\lambda)^{d-2}.
    \end{align*}
\end{lemma}

\begin{proof}[Proof of \Cref{lem:Phi_d_increases_in_f(v*)}]
    Expanding $\Phi_d(f)$ using the binomial theorem, 
    \begin{align*}
        \Phi_d(f) &= \left\langle \sqrt{f}, \left(\mathsf A_f + (d-2) \lambda \mathbf I\right)^{d-1} \sqrt{f} \right\rangle_{\pi_1} \\
        &= \left\langle \sqrt{f},\ \sum_{i=1}^{d} \binom{d-1}{i-1} ((d-2)\lambda)^{d-i} (\mathsf A_f)^{i-1} \sqrt{f} \right\rangle_{\pi_1}\\
        &= \sum_{i=1}^{d} \binom{d-1}{i-1} ((d-2)\lambda)^{d-i} W_{i}(f)
    \end{align*}
    This establishes that $\Phi_d(f)$ is a polynomial in the variables $\{f(u)\}_{u \in X(1)}$ since $W_i(f)$ is a polynomial in $\{f(u)\}_{u \in X(1)}$ for all $i \in \mathbb N$. Taking derivative with respect to $f(v^*)$, we have
    \begin{align*}
        \frac{\partial \Phi_d(f)}{\partial f(v^*)} &= \sum_{i=1}^{d} \binom{d-1}{i-1} ((d-2)\lambda)^{d-i} \frac{\partial W_i(f)}{\partial f(v^*)} \\
        &\geq \sum_{i=1}^{d} \binom{d-1}{i-1} ((d-2)\lambda)^{d-i} i \pi_1(v^*) \mu_{v^*}^{i-1} \tag{\Cref{lem:walk-counting}} \\
        &= \pi_1(v^*) (\mu_{v^*} d + (d-2)\lambda) (\mu_{v^*} + (d-2)\lambda)^{d-2}.
    \end{align*}
    Hence, the lemma stands proved.
\end{proof}
We are now ready to prove the key lemma.

\begin{proof}[Proof of \Cref{claim:bounding-top-face-with-d-dimensional-random-walk}]
    We prove this by induction on dimension $d$. We will assume $\lambda > 0$ and handle $\lambda = 0$ by taking the limit. For $d=1$ the bound is trivial. For $d=2$, observe that the left-hand and right-hand sides are the same for a graph. For any $d \geq 3$, assume the claim holds up to dimension $d-1$.
    
    By viewing $\mathbb E_{\sigma \sim X(d)} [\prod_{v \in \sigma} f(v)]$ as a polynomial in $\{f(u)\}_{u \in X(1)}$, and differentiating it with respect to $f(v^*)$, we have
    \begin{align}
        \frac{\partial}{\partial f(v^*)} \mathbb E_{\sigma \sim X(d)} \left[\prod_{v \in \sigma} f(v)\right] &= \frac{\partial}{\partial f(v^*)} \sum_{\sigma \in X(d)} \pi_d(\sigma) \prod_{v \in \sigma} f(v) \nonumber \\
        &= \sum_{\sigma \supset v^*} \pi_d(\sigma) \prod_{v \in \sigma \setminus \{v^*\}} f(v) \qquad \left(\frac{\partial}{\partial f(v^*)} \prod_{v \in \sigma} f(v) = 0\text{ if }v^* \notin \sigma\right ) \nonumber\\
        &= d \pi_1(v^*) \mathbb E_{\sigma \sim X_{v^*}(d-1)} \left[\prod_{v \in \sigma} f(v)\right] \nonumber \\
        &\leq d \pi_1(v^*)\, \left\langle \sqrt{f_{v^*}}, \left(\mathsf B^{v^*}_{f_{v^*}} + (d-3) \lambda \mathbf I\right)^{d-2} \sqrt{f_{v^*}} \right\rangle_{\pi_1^{v^*}}. \label{eq:derivative-prod-top-face}
    \end{align}
    Here, $f_{v^*}$ is the restriction of $f$ on $X_{v^*}$, and $\mathsf B^{v^*}_{f_{v^*}}$, the corresponding tilted walk operator. In the last step above, we have applied the induction hypothesis on the link $X_{v^*}$. Note that $\mathbb E_{X_{v^*}(1)}[f_{v^*}] = (\mathsf A f)(v^*) = \mu_{v^*}$. Therefore, by calculation similar to that in the beginning of proof of \Cref{thm:hitting}, it holds that $\lVert \mathsf B^{v^*}_{f_{v^*}} \rVert \leq \mu_{v^*} + \lambda$. Plugging this in \eqref{eq:derivative-prod-top-face}, we have
    \begin{align*}
        \frac{\partial}{\partial f(v^*)} \mathbb E_{\sigma \sim X(d)} \left[\prod_{v \in \sigma} f(v)\right] &\leq d\pi_1(v^*) \left\lVert \sqrt{f_{v^*}} \right\rVert^2_2 (\mu_{v^*} + (d-2)\lambda)^{d-2} \nonumber \\
        &= \pi_1(v^*) \mu_{v^*} d (\mu_{v^*} + (d-2)\lambda)^{d-2} \\
        &< \pi_1(v^*) (\mu_{v^*} d + (d-2) \lambda)(\mu_{v^*} + (d-2)\lambda)^{d-2} \tag{$\lambda > 0$} \\
        &\leq \frac{\partial \Phi_d(f)}{\partial f(v^*)}. \tag{\Cref{lem:Phi_d_increases_in_f(v*)}}
    \end{align*}
    In other words, we obtain,
    \begin{align}
        \frac{\partial }{\partial f(v^*)} \left(\mathbb E_{\sigma \sim X(d)} \left[\prod_{v \in \sigma} f(v)\right] - \Phi_d(f)\right) < 0. \label{eq:G-decreases}
    \end{align}
    Consider the polynomial $G(f) \coloneq \mathbb E_{\sigma \sim X(d)} [\prod_{v \in \sigma} f(v)] - \Phi_d(f)$ in variables $\{f(u)\}_{u \in X(1)}$. Suppose it was positive at some point in $[0,1]^{|X(1)|}$. Then, $G(f)$ attains a positive maximum on $[0,1]^{|X(1)|}$, say at $\{f^*(v)\}_{v \in X(1)}$. Recall that by definition of $v^*$, $f^*(v^*) > 0$ and by \eqref{eq:G-decreases}, $\partial G(f)/\partial f^*(v^*) < 0$. Thus, by choosing $f': X(1) \to [0,1]$ such that $f'(v) = f^*(v)$ for all $v \neq v^*$ and $f'(v^*) = f^*(v^*) - \varepsilon > 0$ for small enough $\varepsilon > 0$, we have $G(f') > G(f^*)$. This contradicts the maximality of $f^*$. Hence, it must hold that $G(f)$ is non-positive for all $f$. In other words,
    \begin{align*}
        \mathbb E_{\sigma \sim X(d)} \left[\prod_{v \in \sigma} f(v)\right] \leq \left\langle \sqrt{f}, \left(\mathsf A_f + (d-2) \lambda \mathbf I\right)^{d-1} \sqrt{f} \right\rangle_{\pi_1}.
    \end{align*}
    Hence, the claim stands proved.
\end{proof}

\subsection{Hitting $i$-sets}

We now prove that the vertex level bound may be bootstrapped to the following corollary for hitting $i$-sets of an HDX.

\dviHitting*

\begin{proof}[Proof of \Cref{cor:hitting-d-vs-i}]
Set $m=\lfloor d/i\rfloor$. Consider the $m$-dimensional faces complex $Y=F_X^{(i)}$, which by \Cref{thm:prod-swap-expansion} is an $i\lambda$-two-sided local spectral expander. A top face $\{T_1,\ldots,T_m\}$ of $Y$ can be sampled by
first choosing $\sigma\sim\pi_d$ and then choosing uniformly
$m$ disjoint $i$-subsets of $\sigma$. Each $T_j$ has marginal
$\pi_i$, so $A$, viewed as a subset of vertices of $Y$, has vertex measure at most $\mu$. Applying
\Cref{thm:hitting}, we get
\begin{align*}
    \Pr_{\sigma\sim\pi_d}
    \left[\binom{\sigma}{i}\subseteq A\right]
    &\leq
    \Pr_{\{T_1,\ldots,T_m\}\sim Y(m)}
    [T_1,\ldots,T_m\in A]\\
    &\leq \mu\bigl(\mu+(m-1)i\lambda\bigr)^{m-1}\\
    &\leq \mu\bigl(\mu+(d-1)\lambda\bigr)^{m-1},
\end{align*}
where the last inequality follows from $(m-1)i\leq d-1$.
\end{proof}

\subsection{Tightness of Hitting-Set}

\Cref{thm:hitting} becomes trivial when $\lambda \geq \frac{1}{d-1}$. We end by showing a weaker lower bound for hitting-set that at least top-link expansion beating $\frac{1}{d-1}$ is necessary, based on an analogous concentration lower bound in \cite{dikstein2024chernoff}.

\begin{proposition}[Hitting Lower Bound]
\label{prop:hitting-tight}
    For every $d \ge 2$ there exists an infinite family of
    $d$-dimensional complexes $\{X_n\}$ with top-link expansion
    at most $\frac{1}{d-1}$, and $A \subset X_n(1)$ of measure
    $\mu=\frac{1}{2}$ such that
\begin{equation}\label{eq:hitting-lower-bound}
  \displaystyle
  \Pr_{\sigma\sim\pi_d}[\sigma\subseteq A]
  \geq \frac{1}{2}-o_n(1)
\end{equation}
\end{proposition}

The proof uses the same construction as \cite{dikstein2024chernoff}
based on the `product-based' HDX of
\cite{liu2020high,golowich2021improved} that achieve top-link
expansion exactly $\frac{1}{d-1}$ for $d \geq 3$.
We closely follow the exposition and proof in
\cite{dikstein2024chernoff}. To be self-contained, we briefly
introduce these complexes. Given a connected weighted graph
$G=(V,E,w)$ on $n \geq \max\{4,2(d-1)\}$ vertices, define the
$d$-dimensional product-complex $X_G$ as
\[
X_G(d) =
\left\{
    \{(v_1,s_1),\ldots,(v_d,s_d)\}:
    \{v_i\}_{i \in [d]} \in E,\ 
    \{s_i\}_{i \in [d]} \in \binom{[n]}{d}
\right\}.
\]
In other words, each top face corresponds to an edge in $G$,
and a $d$-face $\{s_1,\ldots,s_d\}$ in the complete complex.
The measure of each top face
$\sigma = \{(v_1,s_1),\ldots,(v_d,s_d)\}$
corresponding to an edge $\{u,v\}$ is proportional to
$w(u,v)\cdot f(j)$, where
\[
f(j)=\binom{d-2}{j-1}^{-1},
\qquad
j=|\{i \in [d]:v_i=u\}|.
\]
Golowich \cite{golowich2021improved} proves that this weighting
results in a complex with connected links and top-link expansion
$\leq \frac{1}{d-1}$.

\begin{proof}[Proof of \Cref{prop:hitting-tight}]
    For sufficiently large even $n$, let $G$ consist of two
    disjoint copies $K^{(1)}_{n/2}$ and $K^{(2)}_{n/2}$ of
    $K_{n/2}$ with an additional edge $e$ passing between them,
    all with uniform weights. Define the set $A$ to be the
    vertices corresponding to the first clique in each part:
    \[
    A \coloneqq
    \{(v,s):v \in V(K^{(1)}_{n/2}),\ s \in [n]\}.
    \]
    $A$ has measure $\frac{1}{2}$ by symmetry. Moreover, any
    top face $\sigma$ corresponding to an edge $\{v,w\}$ of
    $G$ with both vertices in $K^{(1)}_{n/2}$ is entirely
    contained in $A$. Since all base edges have the same
    total weight of top-face extensions, the probability a
    $d$-face corresponds to an edge in $K_{n/2}^{(1)}$ is
    \[
    \frac{\binom{n/2}{2}}{2\binom{n/2}{2}+1}
    = \frac{1}{2}-o_n(1),
    \]
    which proves the desired bound.
\end{proof}

\subsection*{Statement of AI use}
\paragraph{The Chernoff Bound and its Tightness.}
The last author suggested the Hoeffding approach to GPT Astra, which then produced the Trickle-Down-based proof of the Chernoff bound (\Cref{thm:chernoff-one-sided-d-vs-1}).
The first three authors independently came to the Hoeffding approach using GPT Astra,
after exploring many different methods for Chernoff bounds on HDX both independently and with Gemini, GPT Sol, and GPT Astra. 

The example showing the tightness of the Chernoff bound (\Cref{prop:chernoff-tight}) was proved by GPT Astra when prompted to find a distribution over the hypercube with the correct exponential tail and top-link local-spectral expansion.
The authors had previously considered similar distributions in conversation with the same instance of GPT Sol and Astra while trying to prove degree lower bounds for local-spectral HDX.

\paragraph{The Hitting Set Bound.}
The hitting set bound (\Cref{thm:hitting}) was proved by asking GPT Astra to adapt the tilt-based proof of \Cref{thm:chernoff-one-sided-d-vs-1} to the hitting set setting.
The authors used Astra to explore several variants of the produced proof, slightly improving the produced parameters from $\mu(\mu+d\lambda)^{d-1}$ to $\mu(\mu+(d-1)\lambda)^{d-1}$.


\paragraph{General Use.}

Gemini Argon was used to help the authors understand the proof of the hitting-set bound, and for basic expository drafting.
The authors take responsibility for the correctness of all results and their presentation in the paper.

\bibliographystyle{alpha}  
\bibliography{references} 

\appendix
\section{Omitted Proofs}
\label{app:oproofs}

\begin{lemma}[Ostrowski’s version of Sylvester’s law of inertia {\cite[Theorem 1]{ostrowski1959}}]
\label{lem:ostrowski-theorem}
    For Hermitian matrix $A$ and non-singular matrix $C$, both of order $n$, it holds for all $j \in [n]$,
    \begin{align*}
        \lambda_j(C^* A C) = \theta_j \lambda_j(A), \text{ where } \lambda_{\min}(C^* C) \leq \theta_j \leq \lambda_{\max} (C^* C).
    \end{align*}
\end{lemma}


\walkTiltedMeasure*


\begin{proof}[Proof of \autoref{lem:random-walk-tilted-measure}]
    We analyze using the symmetric form of the walk matrix: $\mathsf P = D^{-1/2} A D^{-1/2}$, where $A$ is the weighted adjacency matrix and $D$ is the diagonal degree matrix of the original graph $G$. 

    Let $A'$ be the adjacency matrix of the reweighted graph $G'$, i.e., 
    \[
        A'_{uv} = A'_{vu} =  
            \begin{cases}  
                w(\{u,v\}) g(u) g(v) & \text{if } u \neq v, \\
                0 & \text{if } u = v,
            \end{cases}
    \]
    for any $u, v \in V$.
    Observe that the new degree matrix satisfies 
    \[
    D'_{uu} = g(u) \sum_{v \in N(u)} w(\{u,v\}) g(v) = g(u) (Ag)(u).
    \]
    With some elementary algebra, we can write
    \begin{align*}
        \mathsf P' \coloneqq D'^{-1/2} A' D'^{-1/2} = C^\top \mathsf P C, \text{ where } C = D^{1/2} \operatorname{diag}(g) D'^{-1/2}.
    \end{align*}
    Note that $C$ is a diagonal matrix with entries $C_{uu} = \sqrt{g(u)/(\mathsf S g)(u)}$ for any $u \in V$.
    Therefore, we have
    \begin{align*}
        \lambda_2(\mathsf P') \leq \lambda_{\max}(C^2) \lambda = \max_{u \in V} \frac{g(u)}{(\mathsf S g)(u)} \lambda \leq \frac{\max_{u \in V} g(u)}{\min_{v \in V} g(v)} \lambda~.
    \end{align*}
    Here, the first inequality is due to \Cref{lem:ostrowski-theorem} and $\lambda_2(\mathsf P) = \lambda_2(\mathsf S) \leq \lambda$; 
    the last inequality holds because $\lambda\geq 0$ and $\mathsf S$ is an averaging operator, hence for any $u \in V$, $(\mathsf S g)(u) \geq \min_{v \in V} g(v)$.
    %
\end{proof}

\facesComplexExpansion*

\begin{proof}[Proof of \Cref{claim:disjoint-face-complex-expansion}]
    The proof uses the standard inheritance of spectral expansion by the faces complex through swap walks; see the proof of \cite[Theorem 5.7]{dikstein2024chernoff}. Since $X$ is a $\frac{1 - \eta}{d-1}$-top link expander, by \Cref{thm:trickle-down}, we have, for any $\tau \in X(r)$, where $r \leq d-2$, it holds that $\lambda_2(\mathsf A^\tau) \leq \frac{1 - \eta}{(d-1) - (d-r-2)(1-\eta)}.$ Moreover, note that we also have the direct bound $\lambda_{\min}(\mathsf A^\tau) \geq -1/(d-r-1).$

    Next, consider any co-dimension $2$ face $\sigma \coloneqq \{T_1, \ldots, T_{m-2}\}$ of $Y$. The vertex walk on the link $Y_\sigma$ is equivalent to the $(i,i)$-swap walk $\mathsf S^\sigma_{i,i}$ on the link $X_\sigma$. Thus, to bound the second eigenvalue of the vertex walk on $Y_\sigma$, it suffices to bound that of $\mathsf S^\sigma_{i,i}$. Towards this, observe that the $2i$-skeleton of $X_\sigma$ is a $\gamma$-two-sided local spectral expander, where
    \begin{align*}
        \gamma = \max \left\{\frac{1 - \eta}{(d-1) - ((d - (m-2)i - 2)(1 - \eta))}, \frac{1}{d - mi + 1} \right\}.
    \end{align*}
    This immediately implies, via \Cref{thm:prod-swap-expansion}, that 
    \begin{align*}
        \lambda_2(Y_\sigma) = \lambda_2(\mathsf S^\sigma_{i,i}) \leq i \gamma.
    \end{align*}
    Finally, we set $\theta = 1 - (m-1) i \gamma$, and bound $\theta m$ via elementary algebra. In particular,
    \begin{align*}
        \theta m =\min\left\{\frac{m\bigl((d-1)\eta-(i-1)(1-\eta)\bigr)}{(d-1)-(d-(m-2)i-2)(1-\eta)},\;m\left(1-\frac{(m-1)i}{d-mi+1}\right)\right\}.
    \end{align*}
    For the first term, we have $(d-1)\eta-(i-1)(1-\eta)\geq\eta d-i>0$. Moreover, since $m=\lfloor d/(4i)\rfloor \geq4$,
    \begin{align*}
        (d-1)-(d-(m-2)i-2)(1-\eta) &=(d-1)\eta+\bigl((m-2)i+1\bigr)(1-\eta)\\
        &\leq d+(m-1)i\\
        &<(5m+3)i\\
        &\leq6mi.
    \end{align*}
    Consequently,
    \begin{align*}
        \frac{m\bigl((d-1)\eta-(i-1)(1-\eta)\bigr)}{(d-1)-(d-(m-2)i-2)(1-\eta)} \geq\frac{\eta d/i-1}{6}.
    \end{align*}
    For the second term, $d\geq4mi$ gives $(m-1)i/(d-mi+1)\leq mi/(d-mi)\leq1/3$. Hence
    \begin{align*}
        m\left(1-\frac{(m-1)i}{d-mi+1}\right) \geq\frac{2m}{3} \geq\frac{d/i-4}{6} \geq\frac{\eta d/i-4}{6}.
    \end{align*}
    Taking the minimum of these two bounds yields $\theta m\geq(\eta d/i-4)/6>0$.
\end{proof}

\varclaim*
\begin{proof}[Proof of \Cref{claim:var-d-to-1}]
    Since $\pi_{1,t}$ is equivalent to sampling a top face according to $\pi_{d,t}$ and then taking a random vertex in the sampled face,
    we have, by linearity of expectation,
    $\E_{\sigma \sim \pi_{d,t}}[F(\sigma)] = d\, \E_{v \sim \pi_{1,t}}[f(v)]$.
    Hence, we can write $\var_{\pi_{d,t}}(F)$ as
    \begin{align}
         \var_{\pi_{d,t}}(F)=\E_{\sigma \sim \pi_{d,t}}\left[
            \left(\sum_{v\in \sigma}f(v) - \E_{\tau \sim \pi_{d,t}}\left [\sum_{u\in \tau}f(u)\right]\right)^2
            \right] 
        &= \E_{\sigma \sim \pi_{d,t}}\left[\left(\sum_{v \in \sigma} (f(v)- \E_{\pi_{1,t}}[f])\right)^2\right] \nonumber \\
        &= \E_{\sigma \sim \pi_{d,t}}\left[\sum_{v \in \sigma}h(v)^2 + 2 \sum_{\{u,v\} \in \binom{\sigma}{2}}h(u)h(v)\right] \label{eq:variance-two-terms}
    \end{align}
    Once again, since $\pi_{1,t}$ is equivalent to sampling a top face and then taking a random vertex in the sampled face, the first term in the expression above simply becomes:
    \begin{align}
        \E_{\sigma \sim \pi_{d,t}}\left[\sum_{v \in \sigma} h(v)^2\right] = d\, \E_{v \sim \pi_{1,t}}\left[\left(f(v) - \E_{\pi_{1,t}}[f]\right)^2\right] = d\, \var_{\pi_{1,t}}(f) \label{eq:variance-first-term}~.
    \end{align}
    For the second term in \eqref{eq:variance-two-terms}, observe that 
    \begin{align}
        \E_{\sigma \sim \pi_{d,t}}\left[2 \sum_{u,v \in \sigma, u \neq v}h(u)h(v)\right] 
        &= d(d-1)\, \E_{\sigma \sim \pi_{d,t}}\left[\underset{\{u,v\}\subseteq \sigma}\E [h(u)h(v)]\right] \nonumber \\
        &= d(d-1)\, \E_{\{u,v\} \sim \pi_{2,t}}\left[h(u)h(v)\right] \nonumber \\
        &= d(d-1)\, \langle h, \mathsf A_t h \rangle_{\pi_{1,t}}~. \label{eq:variance-second-term}
    \end{align}
    Here, the second equality holds because sampling a random vertex pair from a top face drawn from $\pi_{d,t}$ is equivalent to sampling from $\pi_{2,t}$.
    The last equality uses the definition of $\mathsf A_t$.
    Now, plugging \eqref{eq:variance-first-term} and \eqref{eq:variance-second-term} in \eqref{eq:variance-two-terms}, we get
    \begin{align*}
        \var_{\pi_{d,t}}(F) &= d\, \var_{\pi_{1,t}}(f) + d(d-1)\, \langle h, \mathsf A_t h \rangle_{\pi_{1,t}}.
    \end{align*}
\end{proof}

\end{document}